\documentclass[A4paper, journal]{IEEEtran}
\usepackage{amsmath,amssymb,amsfonts,mathtools}
\usepackage{amsthm}
\usepackage{bm}
\usepackage{graphicx}
\usepackage{booktabs}
\usepackage{multirow}
\usepackage{algorithm}
\usepackage{algpseudocode}
\usepackage{siunitx}
\usepackage{xcolor}
\usepackage{enumitem}
\usepackage{url}
\usepackage{cite}
\usepackage{subfigure}
\usepackage{array}
\usepackage{makecell}
\usepackage{dsfont}
\usepackage{color,soul}

\def\BibTeX{{\rm B\kern-.05em{\sc i\kern-.025em b}\kern-.08em
T\kern-.1667em\lower.7ex\hbox{E}\kern-.125emX}}
\usepackage{balance}

\newtheorem{theorem}{Theorem}

\newtheorem{proposition}{Proposition}

\makeatletter
\newif\ifCFGcaseOne
\newif\ifCFGcaseTwo
\@ifclasswith{IEEEtran}{12pt}{%
  \@ifclasswith{IEEEtran}{onecolumn}{%
    \@ifclasswith{IEEEtran}{draftclsnofoot}{\CFGcaseOnetrue}{}%
  }{}%
}{}
\@ifclasswith{IEEEtran}{A4paper}{%
  \@ifclasswith{IEEEtran}{journal}{\CFGcaseTwotrue}{}%
}{}
\makeatother

\allowdisplaybreaks[4]

\begin{document}
\bstctlcite{IEEEtranNoRepeatedAuthorDash}

\title{Tube-Structured Package-Native Semantic HARQ for Generative Video Receivers}

\author{
    Xuesong~Wang, \textit{Member, IEEE}, Xinyan~Xie, \textit{Graduate Student Member, IEEE}, \\and Runxin~Zhang, \textit{Member, IEEE}   

\thanks{A preliminary version of this work has been accepted for presentation at the 2026 IEEE Global Communications Conference (GLOBECOM) \cite{Wang2026TubeHARQ}.}
\thanks{
X. Wang is with College of Electronic Information Engineering, Taiyuan University of Technology, Taiyuan, China.
X. Xie is with College of Smart Materials and Future Energy, Fudan University, Shanghai, China.
R. Zhang is with the Department of Electronic Engineering, Tsinghua University, Beijing, China.
}
\thanks{Corresponding author: Runxin Zhang (rxz@mail.tsinghua.edu.cn).
}
}

\markboth{}
{Tube-Structured Package-Native Semantic HARQ for Generative Video Receivers}

\IEEEaftertitletext{\vspace{-1.2em}}

\maketitle

\begin{abstract}
Generative video communication reconstructs video using learned priors and received evidence. When spatially and temporally related evidence is transmitted separately, packet losses can prevent complete reception, while limited communication resources restrict further attempts. We study the retransmission primitive, the set of evidence delivered by one successful hybrid automatic repeat request (HARQ) transmission. Our tube-structured design groups evidence of the same object across frames into packages. Package-native HARQ requests and delivers each package as a whole, with communication cost and transmission time proportional to package size. The receiver requests packages containing missing evidence and can locally regroup evidence without increasing request cost. Convex-order analysis favors package delivery when additional evidence becomes more valuable as reception approaches completion, at the same expected amount of received evidence. The age of incorrect semantics area under the curve (AoIS-AUC) accumulates an online score based on missing evidence and delivery history over communication and computation time. Over a common interval, the same sustained score reduction therefore lowers AoIS-AUC more when achieved earlier. Under burst erasures, fixed packages reduce mean AoIS-AUC relative to separate delivery with tube-aware prioritization by 16.6\% and 25.6\% on the DAVIS and YouTubeVOS datasets, respectively, with comparable final quality using the same receiver.

\end{abstract}


\section{Introduction}

Conventional communication systems aim to recover transmitted symbols reliably over noisy channels. For applications such as multimedia delivery and machine perception, the usefulness of the received information also depends on the reconstructed content or the task performed at the receiver \cite{yang2022semantic,Shao2022TaskOrientedEdgeInference}. Semantic communication brings these application goals into transmission design, emphasizing meaning, task utility, and perceptual fidelity \cite{Qin2023GeneralizedSemCom}. This motivates representations matched to the source structure and the receiver's needs.

Deep joint source-channel coding (JSCC) provides an end-to-end approach to learning such representations for reliable transmission, as demonstrated by early work on wireless image delivery \cite{Bourtsoulatze2019DeepJSCC}. Extending transmission from images to video allows the representation to exploit temporal relationships across successive frames \cite{Lu2019DVC}. For example, DeepWiVe~\cite{Tung2022DeepWiVe} combines motion compensation and residual prediction with deep JSCC, while DVST~\cite{Wang2022DVST} uses temporal context for semantic feature extraction and adaptive bandwidth allocation within and across frames.

When the receiver uses a generative model, the transmitted representation serves as compact evidence for conditioning a learned prior. This allows the receiver to reconstruct content that is not explicitly transmitted \cite{Rombach2022LatentDiffusion,Guo2024DiffusionDrivenSemCom}. Generative video communication systems exploit this capability to reconstruct sequences from multimodal descriptions and selected visual conditions \cite{Yin2025GenerativeVideoSemCom}, or from compact semantic information and reconstructed keyframes \cite{Li2025GoalOrientedVideoGenAI}.

The spatial and temporal arrangement of this evidence affects how it constrains video reconstruction. Video-inpainting methods such as E2FGVI~\cite{Li2022E2FGVI} and ProPainter~\cite{Zhou2023ProPainter} propagate information across frames using motion and visual correspondences to recover missing regions. DiffuEraser~\cite{DiffuEraser2025} combines temporal conditioning with diffusion-based video inpainting. Observations of the same object in neighboring frames can jointly constrain its appearance and motion. Comparable amounts of received evidence can therefore provide different reconstruction constraints, depending on which related observations are available together.

Hybrid automatic repeat request (HARQ) enables the receiver to improve recovery through feedback-guided retransmission. Conventional HARQ combines repeated coded packets or additional redundancy across transmission attempts to recover the same information bits \cite{Chase1985CodeCombining,Hagenauer1988RCPC}. Semantic HARQ extends this control through feature-aware retransmission and combining \cite{Hu2024SemHARQ}, semantic codebooks or bases for image recovery \cite{Liang2025SemanticCodebookHARQ,Zheng2025SemanticBaseHARQ}, and joint source-channel-check coding \cite{Li2026S3CHARQ}. For video conferencing, semantic error detection also supports incremental-redundancy HARQ for keypoint transmission \cite{Jiang2023SVC}. Diffusion-aided generative systems use receiver-driven requests to supply additional evidence when reconstruction quality is insufficient \cite{Wang2025DiffSemAdaptiveRequests}. 

The delivery of additional evidence also depends on how related information is grouped and prioritized for transmission. In 3GPP Release 18, protocol data unit (PDU) Sets group packets carrying an application unit, such as a video frame or slice, and their relative importance can guide packet discarding during congestion \cite{ThreeGPP23501Rel18}. Semantic packetization studies examine word and token grouping under erasures, including repeated transmissions for text-to-image generation \cite{Lee2025SMART,Lee2026SemPALook}. Dependency-aware reliability allocation accounts for prerequisite packets needed to interpret scene-graph information \cite{Liu2026DependencyHARQ}.

In generative video HARQ, evidence associated with the same object across frames may be distributed across several transmission units. The receiver can prioritize such evidence in its requests, but losses affecting those units can leave only part of it available for reconstruction. Acquiring the remaining evidence requires further attempts, whose communication and latency costs limit how many retransmissions a practical system can support \cite{Avranas2018EnergyLatencyHARQ}. Limited computational resources also constrain how often the receiver can reconstruct the video from the accumulated evidence \cite{Yeo2022NeuroScaler}.

We call the set of evidence delivered by one successful HARQ transmission the \emph{retransmission primitive}. When related evidence is transmitted through separate HARQ units, each unit has its own success or erasure outcome. A package of related evidence can instead serve as one HARQ unit for requests and delivery. Successful delivery then makes all evidence in the package available together, whereas erasure contributes none. Request ranking determines which evidence is requested next, while the retransmission primitive determines which evidence becomes available together.

Consequently, package delivery can increase the probability of complete reception of a related group at the same expected amount of received evidence. For an initially missing group, convex-order analysis shows that package delivery maximizes expected utility when additional evidence is assigned increasing marginal value as reception approaches completion \cite{Shaked2007StochasticOrders}. Linear utility gives both delivery modes the same expected value. This isolates the value of receiving related evidence together from that of receiving more evidence. 

Evaluating the effect of the retransmission primitive requires accounting for recovery throughout the interaction. Endpoint PSNR, SSIM, and perceptual distance describe the final reconstruction but do not capture recovery progress or the associated communication and computation time. The age of incorrect information accounts for both estimation error and its persistence \cite{Maatouk2023AoIIEnabler}, and has been studied under HARQ with constrained resources \cite{bountrogiannis2025aoii_harq}. Related semantic-age formulations consider the timeliness of task-relevant information \cite{Han2026AoISRemoteMonitoring}. We accordingly formulate the age of incorrect semantics area under the curve (AoIS-AUC) as the accumulation of recovery cost over transmission, feedback, and reconstruction time, from initialization through the HARQ rounds. During online HARQ, a score computed from missing evidence and delivery history tracks progress between reconstruction calls and supplies the recovery cost used in our experiments. Over a common evaluation interval, the same sustained reduction in recovery cost contributes for longer when achieved earlier.

To this end, we develop tube-structured package-native semantic HARQ for generative video receivers. In our implementation, latent blocks of encoded video frames carry the transmitted evidence. Blocks associated with the same object across frames form tubes, and each tube is divided into packages under size and frame-count limits. Residual background evidence is packaged under the same constraints. The receiver requests these packages according to the evidence it still lacks. We evaluate how package delivery changes recovery under matched communication and reconstruction budgets.

The main contributions are summarized below.
\begin{itemize}[leftmargin=0.4cm]
    \item We establish the retransmission primitive as a protocol design variable by modeling how each successful HARQ event changes the set of available evidence. The resulting analysis proves a convex-order advantage for package delivery under convex utilities at equal expected coverage and quantifies the accumulated gains from sustained early reductions in recovery cost.

    \item We design tube-package requests (TP), which update priorities within a fixed catalog as evidence arrives, and Guarded Local (GL) tube-package requests, which replace received package members with missing ones. We prove that GL preserves TP's requested missing evidence without increasing request cost and bound its additional local deficit reduction upon successful delivery.

    \item We demonstrate an improvement over tube-aware requests for individual latent blocks, with TP reducing mean AoIS-AUC by 16.6\% on DAVIS and 25.6\% on YouTubeVOS and GL achieving further reductions at low-to-moderate erasure rates. Diagnostics of support completion and recovery trajectories link these gains to joint evidence availability. Both policies use fewer reconstruction calls on average while retaining comparable endpoint quality with the same generative receiver.
\end{itemize}

\begin{figure*}[!t]
    \centering
    \includegraphics[width=\linewidth]{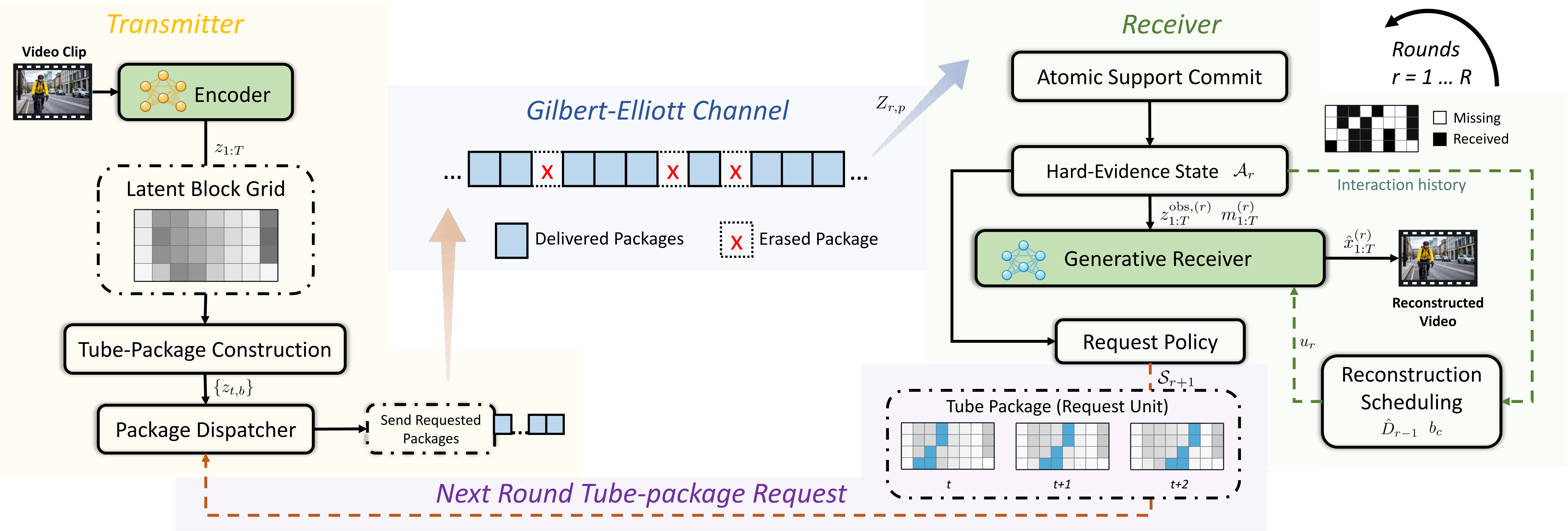}
    \caption{Receiver-driven semantic HARQ with a package-native forward link. The receiver requests temporally local tube packages, successful packages commit their complete latent supports, and the updated evidence conditions the next reconstruction and feedback decision.}
    \label{fig:system_primitive}
\end{figure*}

\section{Package-Native HARQ}
\label{sec:system_model}

We consider receiver-driven semantic HARQ for video transmission over a packet-erasure channel, as illustrated in Fig.~\ref{fig:system_primitive}. The transmitter encodes the video into latent blocks and organizes related blocks across frames into tube packages, with package member lists shared by both endpoints. After an initial payload, the receiver identifies missing latent blocks and feeds back requests for packages containing them, subject to a per-round limit on the total number of transmitted latent blocks. The transmitter sends the requested packages, and each successful delivery adds all package members to the accumulated evidence. The updated set of received blocks guides subsequent requests and, together with a mask of missing positions, provides the input to the generative model. The receiver schedules reconstruction using an online recovery-state score, subject to a limit on the total number of reconstruction calls over the interaction. Transmission, feedback, and reconstruction jointly determine the elapsed interaction time.

\subsection{System Architecture}
\label{subsec:system_flow}

Let $x_{1:T}=\{x_t\}_{t=1}^{T}$ denote a video clip of $T$ frames, where $x_t\in\mathbb R^{C\times H\times W}$ and $C$, $H$, and $W$ are the number of channels, height, and width of a frame, respectively. A pretrained encoder $E(\cdot)$ produces
\begin{equation}
z_t=E(x_t)\in\mathbb R^{C_L\times H_L\times W_L},
\qquad t=1,\ldots,T,
\label{eq:latent_encoding_main}
\end{equation}
where $C_L$ is the number of latent channels and $H_L\times W_L$ is the latent spatial resolution. Each $z_t$ is partitioned spatially into $N$ latent blocks $\{z_{t,b}\}_{b=1}^{N}$, where $b$ indexes the block position within a frame. The complete latent-block index set is
\begin{equation}
\mathcal U\triangleq
\{(t,b):t\in\{1,\ldots,T\},\ b\in\{1,\ldots,N\}\}.
\label{eq:latent_universe_main}
\end{equation}
Thus, an element $e=(t,b)\in\mathcal U$ identifies the latent block $z_{t,b}$.

Let $\mathcal A_r\subseteq\mathcal U$ contain the indices of all latent blocks successfully received through round $r$, where $r=0,\ldots,R$ and $R$ is the HARQ round horizon. In particular, $r=0$ denotes initialization, so $\mathcal A_0$ indexes the blocks received in the initial payload. The blocks still unavailable after round $r$ form $\mathcal M_r\triangleq\mathcal U\setminus\mathcal A_r$. The received blocks constitute hard evidence, and the content inferred by the generative model does not change $\mathcal A_r$.

The receiver assembles the accumulated latent observations $z_{1:T}^{\mathrm{obs},(r)}$ and a binary mask $m_{1:T}^{(r)}$ representing the missing set $\mathcal M_r$. Their entries at each latent-block position $(t,b)\in\mathcal U$ are defined by
\begin{align}
z_{t,b}^{\mathrm{obs},(r)}
&\triangleq z_{t,b}\mathds{1}[(t,b)\in\mathcal A_r],
\label{eq:observed_latent_main}\\
m_{t,b}^{(r)}
&\triangleq\mathds{1}[(t,b)\in\mathcal M_r],
\label{eq:missing_mask_main}
\end{align}
where $\mathds{1}[\cdot]$ is the indicator function and $m_{t,b}^{(r)}\in\{0,1\}$. Assembling these blockwise quantities in their original spatial and temporal positions gives $z_{1:T}^{\mathrm{obs},(r)}$ and $m_{1:T}^{(r)}$, respectively.

Let $G(\cdot,\cdot)$ be the pretrained generative video receiver, which maps the masked latent observations and their masks to a reconstructed clip. Denote the displayed estimate by $\hat x_{1:T}^{(r)}=\{\hat x_t^{(r)}\}_{t=1}^{T}$, with $\hat x_t^{(r)}\in\mathbb R^{C\times H\times W}$. Both $E$ and $G$ remain fixed during interaction. Let $u_r\in\{0,1\}$ indicate whether the receiver runs $G$ in round $r$. The total number of reconstruction calls, including initialization, is limited by $b_c\in\mathbb Z_{\ge0}$. Starting from the initial displayed estimate $\hat x_{1:T}^{(0)}$, the displayed reconstruction evolves as
\begin{equation}
\hat x_{1:T}^{(r)}=
\begin{cases}
G\!\left(z_{1:T}^{\mathrm{obs},(r)},m_{1:T}^{(r)}\right),&u_r=1,\\
\hat x_{1:T}^{(r-1)},&u_r=0,
\end{cases}
\label{eq:reconstruction_main}
\end{equation}
for $r=1,\ldots,R$. After each delivery round, the receiver updates an online recovery-state score $\hat D_r\in[0,1]$ from the accumulated evidence and interaction history. It summarizes unresolved recovery conditions and drives the budgeted reconstruction rule.

\subsection{Tube-Package Design}
\label{subsec:atomic_transport}

To specify the support delivered by one transmission, let $\mathfrak O$ be a finite family of admissible channel-visible objects. Each object $o\in\mathfrak O$ carries latent blocks indexed by a nonempty set $\mathrm{supp}(o)\subseteq\mathcal U$, which we call its support. Its communication cost is $c_o\triangleq|\mathrm{supp}(o)|$, measured in latent-block units. Let $\mathfrak O_r\subseteq\mathfrak O$ denote the objects available for selection in round $r$. The receiver returns a request
\begin{equation}
\mathcal S_r\subseteq\mathfrak O_r,
\qquad \sum_{o\in\mathcal S_r}c_o\le K,
\label{eq:req_budget_main}
\end{equation}
where $K$ is the per-round communication budget. Feedback is reliable, and each requested identifier resolves to a member list shared by both endpoints.

Requested objects are serialized in round order, with a deterministic order within each request set. The forward channel follows a two-state Gilbert--Elliott (GE) process \cite{Gilbert1960Burst,Elliott1963Burst}. With states ordered as successful delivery and erasure, the transition matrix between consecutive transmitted objects is
\begin{equation}
\begin{pmatrix}
1-p_{01} & p_{01}\\
p_{10} & 1-p_{10}
\end{pmatrix},
\qquad p_{01},p_{10}\in(0,1].
\label{eq:ge_transition_main}
\end{equation}
The stationary packet erasure rate (PER) is $p_{01}/(p_{01}+p_{10})$, and the mean erasure burst length is $1/p_{10}$ transmitted objects. The channel advances once per object, using one erasure law for all supports, with size charged through $c_o$ and transmission duration. Fixing this event-level law exposes how support commitment changes delivery coupling under the same reliability model.

For $o\in\mathcal S_r$, let $Z_{r,o}\in\{0,1\}$ indicate successful delivery. The object's support is committed atomically upon success, giving
\begin{equation}
\mathcal A_r
=\mathcal A_{r-1}\cup
\bigcup_{o\in\mathcal S_r:\,Z_{r,o}=1}\mathrm{supp}(o),
\qquad r=1,\ldots,R.
\label{eq:availability_update_main}
\end{equation}
Success makes every member of the object available, whereas erasure contributes none. This committed support defines the retransmission primitive. A singleton object $e\in\mathcal U$ has $\mathrm{supp}(e)=\{e\}$ and $c_e=1$. Grouping several such indices into one object changes their delivery coupling while retaining the sum of their latent-block costs.

We construct the fixed package catalog before HARQ interaction. Foreground-object masks are projected onto the latent grid, and blocks associated with the same object across frames form a tube. Blocks from temporally neighboring frames within each tube are grouped into packages subject to the member-count and frame-count limits. Overlapping assignments are resolved, and blocks not assigned to foreground packages are grouped into residual-background packages under the same limits. The resulting finite, fixed catalog $\mathcal C$ indexes packages with nonempty member sets $\mathcal P_p\subseteq\mathcal U$, $p\in\mathcal C$, satisfying
\begin{equation}
\mathcal U=\bigcup_{p\in\mathcal C}\mathcal P_p,
\qquad
\mathcal P_p\cap\mathcal P_{p'}=\emptyset
\quad\text{for }p\ne p'.
\label{eq:catalog_partition_main}
\end{equation}
For each package, $\operatorname{own}(p)$ identifies its owner tube, and $\ell_p\triangleq|\{t:\exists b,\ (t,b)\in\mathcal P_p\}|$ is the number of frames represented in its support. Each package is a channel-visible object with $\mathrm{supp}(p)=\mathcal P_p$ and $ c_p=|\mathcal P_p|$.

The catalog's member lists and tube metadata are available at both endpoints before the interactive rounds. A requested package is transmitted with its complete support and charged its full cost even if some members have already been received.

\subsection{Receiver-Driven Package Selection}
\label{subsec:tube_catalog_primitives}

\begin{algorithm}[t]
\caption{Guarded Local tube-package refinement}
\label{alg:gl_local_refinement_main}
\begin{algorithmic}[1]
\Require TP request $\mathcal S_r^{\mathrm{TP}}$; state $\mathcal A_{r-1}$; catalog $\mathcal C$; fixed utilities $\{\nu_e\}$
\State Form $\mathcal M_{r-1}=\mathcal U\setminus\mathcal A_{r-1}$
\State Partition $\mathcal S_r^{\mathrm{TP}}$ into disjoint local groups $\{\mathcal Q_{r,j}\}_j$
\State Register local packages satisfying the member-count and frame-count limits to form $\mathcal C_r^{\mathrm{GL}}$ by \eqref{eq:gl_dynamic_catalog_main}
\For{each local group $\mathcal Q_{r,j}$}
    \State Form its core, local support set, and candidate family $\mathcal N_r(\mathcal Q_{r,j})$
    \State Identify candidates satisfying \eqref{eq:gl_core_guard_main} and \eqref{eq:gl_cost_guard_main}
    \If{a feasible candidate exists}
        \State Select a feasible $\widetilde{\mathcal Q}_{r,j}$ maximizing $F_r(\cdot;\mathcal Q_{r,j})$, with a fixed tie-break
    \Else
        \State Set $\widetilde{\mathcal Q}_{r,j}\leftarrow\mathcal Q_{r,j}$
    \EndIf
\EndFor
\State Set $\mathcal S_r^{\mathrm{GL}}\leftarrow\bigcup_j\widetilde{\mathcal Q}_{r,j}$
\end{algorithmic}
\end{algorithm}

We define \emph{tube-package requests (TP)} to select packages from the fixed catalog, with $\mathfrak O_r=\mathcal C$. At the start of round $r$, the uncovered fraction of package $p\in\mathcal C$ is
\begin{equation}
\rho_{p,r}\triangleq\frac{|\mathcal P_p\cap\mathcal M_{r-1}|}{|\mathcal P_p|}.
\label{eq:package_uncovered_fraction_main}
\end{equation}
Packages with unresolved evidence form the active candidate set
\begin{equation}
\mathcal V_r^{\mathrm{pkg}}
\triangleq\{p\in\mathcal C:\rho_{p,r}>0\}.
\label{eq:active_package_candidates_main}
\end{equation}
For a tube $i$, let $\mathcal T_i\subseteq\{1,\ldots,T\}$ be the nonempty set of frames in which its mask is present, and let $a_{i,t}$ be its mask area on the resized input grid at frame $t$. Its mean visible area is $\bar a_i\triangleq|\mathcal T_i|^{-1}\sum_{t\in\mathcal T_i}a_{i,t}$. TP assigns each active package the score
\begin{equation}
s_{p,r}^{\mathrm{TP}}
=w_1\rho_{p,r}+w_2\bar a_{\operatorname{own}(p)}+w_3\ell_p,
\qquad p\in\mathcal V_r^{\mathrm{pkg}},
\label{eq:package_score_main}
\end{equation}
where $w_1,w_2,w_3$ are fixed design weights. The uncovered fraction responds to the current missing evidence, while the remaining terms describe the owner's spatial extent and the package's temporal support.

Let $\mathcal G_K(\mathcal V,s)$ denote a deterministic budgeted selector on a finite candidate family $\mathcal V$ with score function $s$. Starting with budget $K$, it scans candidates in descending score order with a fixed tie-break, accepting each candidate that fits within the remaining budget and skipping those that do not. The TP request is
\begin{equation}
\mathcal S_r^{\mathrm{TP}}
=\mathcal G_K\!\left(\mathcal V_r^{\mathrm{pkg}},s_{\cdot,r}^{\mathrm{TP}}\right),
\label{eq:tp_policy_unified_main}
\end{equation}
where $s_{\cdot,r}^{\mathrm{TP}}$ is the mapping $p\mapsto s_{p,r}^{\mathrm{TP}}$.

As delivery proceeds, some members of a fixed package may already be available. We define \emph{Guarded Local (GL) tube-package requests} to refine TP's package selection. A replacement can omit received blocks and include neighboring missing blocks, while retaining every missing block selected by TP without increasing request cost. In round $r$, GL registers a finite collection $\mathcal C_r^{\mathrm{dyn}}$ of such packages, giving the augmented catalog
\begin{equation}
\mathcal C_r^{\mathrm{GL}}\triangleq\mathcal C\cup\mathcal C_r^{\mathrm{dyn}}.
\label{eq:gl_dynamic_catalog_main}
\end{equation}
The available object family is now $\mathfrak O_r=\mathcal C_r^{\mathrm{GL}}$. Each registered package has an explicit member set known to both endpoints, follows the same member-count and frame-count limits, and uses the same support and size-proportional cost definitions as the fixed packages.

For any package group $\mathcal X\subseteq\mathcal C_r^{\mathrm{GL}}$, define $\mathrm{supp}(\mathcal X)\triangleq\bigcup_{p\in\mathcal X}\mathcal P_p$. GL partitions $\mathcal S_r^{\mathrm{TP}}$ into disjoint local groups $\{\mathcal Q_{r,j}\}_j$ of temporally neighboring packages from the same tube. Consider one such group $\mathcal Q_r$. The missing blocks in this group form its missing core, 
\begin{equation}
\mathrm{core}_r(\mathcal Q_r)
\triangleq\mathrm{supp}(\mathcal Q_r)\cap\mathcal M_{r-1}.
\label{eq:gl_core_main}
\end{equation}
Local candidates regroup missing blocks from the group, temporally neighboring packages of the same tube, and adjacent residual-background supports. Define the local support set $\mathcal L_r(\mathcal Q_r)\subseteq\mathcal U$ as the union of the group's support and the supports of its registered candidates, so that 
\begin{equation}
\mathrm{supp}(\mathcal Q_r)\subseteq\mathcal L_r(\mathcal Q_r).
\label{eq:local_universe_contains_baseline}
\end{equation}
For fixed nonnegative element utilities $\{\nu_e\}_{e\in\mathcal U}$, define the value of the missing support requested by a package group
\begin{equation}
F_r(\mathcal X;\mathcal Q_r)\triangleq
\sum_{\substack{e\in\mathrm{supp}(\mathcal X)\cap\mathcal L_r(\mathcal Q_r)\\e\in\mathcal M_{r-1}}}\nu_e.
\label{eq:local_certified_value}
\end{equation}
Under uniform utilities $\nu_e=1$, this is the number of currently missing local elements covered by $\mathcal X$. 
Nonuniform choices can reflect block importance while preserving the local guarantees.

Let $\mathcal N_r(\mathcal Q_r)\subseteq 2^{\mathcal C_r^{\mathrm{GL}}}$ be the finite family of registered local replacement groups. The implementation uses uniform element utilities and constructs at most one replacement group by selecting local candidate packages in a fixed priority order within the group cost. A candidate $\widetilde{\mathcal Q}_r\in\mathcal N_r(\mathcal Q_r)$ is feasible if it preserves the TP missing core without increasing the local request cost,
\begin{align}
\mathrm{core}_r(\mathcal Q_r)
&\subseteq\mathrm{supp}(\widetilde{\mathcal Q}_r),
\label{eq:gl_core_guard_main}\\*
\sum_{p\in\widetilde{\mathcal Q}_r}c_p
&\le\sum_{p\in\mathcal Q_r}c_p.
\label{eq:gl_cost_guard_main}
\end{align}
Among feasible candidates, GL selects one maximizing $F_r(\cdot;\mathcal Q_r)$, with a deterministic tie-break, and retains $\mathcal Q_r$ if no feasible replacement exists.

Since $\mathrm{supp}(\mathcal Q_r)\subseteq\mathcal L_r(\mathcal Q_r)$, the TP value is
\[
F_r(\mathcal Q_r;\mathcal Q_r)
=\sum_{e\in\mathrm{core}_r(\mathcal Q_r)}\nu_e.
\]
Core preservation and nonnegative utilities therefore imply
\begin{equation}
F_r(\widetilde{\mathcal Q}_r;\mathcal Q_r)
\ge F_r(\mathcal Q_r;\mathcal Q_r).
\label{eq:gl_local_value_analysis}
\end{equation}
This value certificate holds for every feasible replacement, while maximizing $F_r$ prioritizes coverage of additional missing evidence within the local support set.

Applying the local selection procedure to all TP groups yields
\begin{equation}
\mathcal S_r^{\mathrm{GL}}
=\mathcal R_{\mathrm{GL}}\!\left(
\mathcal S_r^{\mathrm{TP}},\mathcal A_{r-1}\right),
\label{eq:gl_policy_unified_main}
\end{equation}
where $\mathcal R_{\mathrm{GL}}$ assembles the selected replacements and retained TP groups, with the catalog and candidate-construction rules treated as fixed parameters. The group-wise core and cost constraints preserve all currently missing support selected by TP without increasing the round request cost.
Algorithm~\ref{alg:gl_local_refinement_main} summarizes the local refinement procedure.

\begin{algorithm}[t]
\caption{Package-native HARQ with budgeted video reconstruction}
\label{alg:request_policy_main}
\begin{algorithmic}[1]
\Require Initial state $\mathcal A_0,\hat x_{1:T}^{(0)},\hat D_0,u_0$; catalog $\mathcal C$; policy $\pi\in\{\mathrm{TP},\mathrm{GL}\}$; budgets $K,b_c$; horizon $R$
\State Set $t_0$ by \eqref{eq:initial_time_main}
\For{$r=1,\ldots,R$}
    \State Set $u_r$ by \eqref{eq:compute_trigger_main}
    \State Form $\mathcal M_{r-1}=\mathcal U\setminus\mathcal A_{r-1}$ and the active set by \eqref{eq:active_package_candidates_main}
    \State Compute TP scores and $\mathcal S_r^{\mathrm{TP}}$ by \eqref{eq:package_score_main}-\eqref{eq:tp_policy_unified_main}
    \If{$\pi=\mathrm{GL}$}
        \State Set $\mathcal S_r\leftarrow\mathcal R_{\mathrm{GL}}(\mathcal S_r^{\mathrm{TP}},\mathcal A_{r-1})$ by \eqref{eq:gl_policy_unified_main}
    \Else
        \State Set $\mathcal S_r\leftarrow\mathcal S_r^{\mathrm{TP}}$
    \EndIf
    \State Feed back $\mathcal S_r$ and transmit its objects in deterministic order
    \State Observe $Z_{r,o}$ and update $\mathcal A_r$ by \eqref{eq:availability_update_main}
    \State Set $\mathcal M_r\leftarrow\mathcal U\setminus\mathcal A_r$ and form $z_{1:T}^{\mathrm{obs},(r)},m_{1:T}^{(r)}$ by \eqref{eq:observed_latent_main}-\eqref{eq:missing_mask_main}
    \If{$u_r=1$}
        \State Set $\hat x_{1:T}^{(r)}\leftarrow G(z_{1:T}^{\mathrm{obs},(r)},m_{1:T}^{(r)})$
    \Else
        \State Retain $\hat x_{1:T}^{(r)}\leftarrow\hat x_{1:T}^{(r-1)}$
    \EndIf
    \State Update $\hat D_r$ from the current evidence state and interaction history
    \State Update $\Delta_r,t_r$ by \eqref{eq:time_increment_main}-\eqref{eq:time_update_main}
\EndFor
\end{algorithmic}
\end{algorithm}

\subsection{Reconstruction Scheduling and Recovery Cost}
\label{subsec:package_harq_gl}

Reconstruction calls satisfy $\sum_{r=0}^{R}u_r\le b_c$. Under both policies, the receiver decides at the start of round $r$ whether to reconstruct after delivery, according to
\begin{equation}
u_r=
\mathds{1}[\hat D_{r-1}>\theta_{\mathrm{trig}}]
\mathds{1}\!\left[\sum_{i=0}^{r-1}u_i<b_c\right],
\label{eq:compute_trigger_main}
\end{equation}
for $r=1,\ldots,R$, where $\theta_{\mathrm{trig}}$ is a fixed score threshold.

TP and GL select requests using only the set of received blocks, previous requests, and fixed tube metadata, independently of the displayed reconstruction and $\hat D_r$. Hence, reconstruction scheduling changes when the accumulated evidence is rendered, but does not feed back into the TP/GL evidence-acquisition decisions. Evidence acquisition can therefore continue between reconstruction calls.

The elapsed-time model accounts for both transport and reconstruction. Let $c_{\mathrm{init}}$ denote the initial transmission time, $c_{\mathrm{RTT}}$ the feedback round-trip time, $c_{\mathrm{pkt}}$ the transmission time per latent block, and $c_{\mathrm{inp}}$ the time required for one reconstruction. Initialization ends at
\begin{equation}
t_0\triangleq c_{\mathrm{init}}+c_{\mathrm{inp}}u_0.
\label{eq:initial_time_main}
\end{equation}
For round $r$, the duration $\Delta_r$ and completion time $t_r$ are
\begin{align}
\Delta_r
&\triangleq c_{\mathrm{RTT}}+c_{\mathrm{pkt}}\sum_{o\in\mathcal S_r}c_o+c_{\mathrm{inp}}u_r,
\label{eq:time_increment_main}\\
t_r&\triangleq t_0+\sum_{i=1}^{r}\Delta_i.
\label{eq:time_update_main}
\end{align}
The reconstruction decision thus affects both the displayed state and elapsed time, while transmission time scales with the total number of requested package members.

Let $D_r\ge0$ denote a finite recovery cost at checkpoint $r=0,\ldots,R$, with larger values indicating a less resolved recovery state. The accumulated-cost formulation does not prescribe a particular functional form for $D_r$; the online score used in the experiments is specified in Sec.~\ref{subsec:exp_setup_baselines}.
Under the post-round checkpoint convention, define the cost trajectory
\begin{equation}
D(\tau)=
\begin{cases}
D_0,&0\le\tau\le t_0,\\
D_r,&t_{r-1}<\tau\le t_r,\quad r=1,\ldots,R.
\end{cases}
\label{eq:distortion_trajectory_main}
\end{equation}
Under this convention, the post-round checkpoint cost $D_r$ is weighted by the duration required to complete round $r$. The corresponding age of incorrect semantics area under the curve (AoIS-AUC) is
\begin{equation}
J_{\mathrm{AoIS}}
\triangleq\int_0^{t_R}D(\tau)\,d\tau
=t_0D_0+\sum_{r=1}^{R}\Delta_rD_r.
\label{eq:aoiis_auc_evaluated_main}
\end{equation}
This objective accumulates recovery cost over the communication and computation time in $[0,t_R]$. More generally, for a nonnegative integrable temporal weight $\kappa(\tau)$ on $[0,t_R]$, the same trajectory has the weighted representation
\begin{equation}
J_{\mathrm{AoIS}}^{\kappa}
\triangleq\int_0^{t_R}\kappa(\tau)D(\tau)\,d\tau
=\sum_{r=0}^{R}\lambda_rD_r,
\label{eq:aoiis_auc_main_sys}
\end{equation}
where
\begin{equation}
\lambda_0\triangleq\int_0^{t_0}\kappa(\tau)\,d\tau,
\qquad
\lambda_r\triangleq\int_{t_{r-1}}^{t_r}\kappa(\tau)\,d\tau
\label{eq:aoiis_interval_weights_main}
\end{equation}
for $r=1,\ldots,R$. The objective in \eqref{eq:aoiis_auc_evaluated_main} uses $\kappa(\tau)=1$, giving $\lambda_0=t_0$ and $\lambda_r=\Delta_r$.

Algorithm~\ref{alg:request_policy_main} summarizes the complete interaction. From the initialized receiver state, each round selects package supports, commits successful deliveries, and applies the budgeted reconstruction rule to the updated observations. The resulting evidence states determine the inputs to $G$, and the elapsed durations supply the weights for the recovery objectives.

\section{Analysis of the Retransmission Primitive}
\label{sec:primitive_analysis}

In this section, we analyze how the retransmission primitive affects evidence accumulation, support completion, and the value of early recovery, and establish the local guarantees of GL.

\subsection{Evidence Availability Paths}
\label{subsec:primitive_availability_path}

The set update in \eqref{eq:availability_update_main} records the support committed by each successful object. To describe its effect on individual latent blocks, let
\begin{equation}
A_e^{(r)}\triangleq\mathds{1}[e\in\mathcal A_r],
\qquad
q_e^{(r)}\triangleq\Pr(A_e^{(r)}=1),
\label{eq:element_availability_marginals}
\end{equation}
for $e\in\mathcal U$ and $r=0,\ldots,R$. The probability is taken over the request and channel randomness induced by the policy. Write $\mathcal S_r(e)\triangleq\{o\in\mathcal S_r:e\in\mathrm{supp}(o)\}$ for the requested objects carrying $e$. Along any realized request-and-delivery path,
\begin{equation}
A_e^{(r)}
=1-\left(1-A_e^{(0)}\right)
\prod_{i=1}^{r}\prod_{o\in\mathcal S_i(e)}(1-Z_{i,o}),
\label{eq:element_availability_general}
\end{equation}
where empty products equal one. An initially missing element remains unavailable exactly when every attempted object carrying it is erased. This is a pathwise identity, so it also applies to adaptive requests and correlated GE erasures.

The primitive enters \eqref{eq:element_availability_general} through the membership of elements in transmitted objects. A package success makes its members available together, whereas separate objects can succeed at different attempts. Request ranking determines which objects are attempted; their supports determine which availability indicators change together.

Using the fixed nonnegative element utilities $\{\nu_e\}_{e\in\mathcal U}$ from Sec.~\ref{subsec:tube_catalog_primitives}, define the additive deficit
\begin{equation}
\bar D_r^\nu\triangleq
\sum_{e\in\mathcal U}\nu_e(1-A_e^{(r)}).
\label{eq:hard_missing_surrogate}
\end{equation}
This quantity measures the utility of evidence still missing at round $r$ and is a particular recovery cost $D_r$ determined by $\mathcal A_r$. The following result establishes a basic comparison of evidence paths.

\begin{proposition}[Monotonicity of the additive deficit]
\label{prop:path_dominance}
Consider policies $\pi$ and $\pi'$ with a common clip and initial evidence state. If a coupled realization satisfies
\begin{equation}
\mathcal A_r^\pi\supseteq\mathcal A_r^{\pi'},
\qquad r=0,\ldots,R,
\label{eq:pathwise_set_dominance}
\end{equation}
then $\bar D_r^{\nu,\pi}\le\bar D_r^{\nu,\pi'}$ at every round for any common nonnegative utility vector. Consequently, for any common nonnegative interval weights $\{\lambda_r\}_{r=0}^{R}$,
\begin{equation}
\sum_{r=0}^{R}\lambda_r\bar D_r^{\nu,\pi}
\le
\sum_{r=0}^{R}\lambda_r\bar D_r^{\nu,\pi'}.
\label{eq:pathwise_aois_surrogate_dominance}
\end{equation}
If instead the availability probabilities satisfy
\begin{equation}
q_{e,\pi}^{(r)}\ge q_{e,\pi'}^{(r)},
\qquad e\in\mathcal U,\quad r=0,\ldots,R,
\end{equation}
then \eqref{eq:pathwise_aois_surrogate_dominance} holds in expectation for any common deterministic nonnegative interval-weight vector.
\end{proposition}

\begin{proof}
Set inclusion gives $1-A_{e,\pi}^{(r)}\le1-A_{e,\pi'}^{(r)}$ for every element and round. Multiplying by $\nu_e\ge0$ and summing over $e$ yields the round-wise deficit inequality. A further sum with weights $\lambda_r\ge0$ gives \eqref{eq:pathwise_aois_surrogate_dominance}. For probability dominance, linearity of expectation gives
\begin{align}
\mathbb E[\bar D_r^{\nu,\pi}]
&=\sum_{e\in\mathcal U}\nu_e(1-q_{e,\pi}^{(r)})\notag\\
&\le\sum_{e\in\mathcal U}\nu_e(1-q_{e,\pi'}^{(r)})
=\mathbb E[\bar D_r^{\nu,\pi'}].
\end{align}
Summing these inequalities with the common deterministic weights proves the expectation statement.
\end{proof}

The evidence path can also be separated from reconstruction scheduling. Fix a deterministic request rule
as in TP and GL, and let $u=(u_0,\ldots,u_R)$ and $u'=(u'_0,\ldots,u'_R)$ be two reconstruction schedules. Under a common initial evidence state and the same serialized GE state sequence, the two schedules produce identical requests and
\begin{equation}
\mathcal A_r(u)=\mathcal A_r(u'),
\qquad r=0,\ldots,R.
\label{eq:schedule_evidence_invariance}
\end{equation}
Indeed, identical received sets and identical previous requests give the same next request and serialization order; the coupled object outcomes then give the same updated set by \eqref{eq:availability_update_main}. Induction establishes \eqref{eq:schedule_evidence_invariance}. Scheduling changes when this evidence is used by $G$ and the elapsed durations in \eqref{eq:time_increment_main}, while the round-indexed evidence path remains fixed.

Proposition~\ref{prop:path_dominance} shows how additional useful evidence reduces an additive deficit. Such a comparison depends only on elementwise availability. It does not distinguish delivery laws with equal marginals but different probabilities of completing a coherent support. This joint availability is the focus of the next result.

\subsection{Completion Value of Atomic Delivery}
\label{subsec:coherent_delivery_theory}

Consider a coherent latent support $P\subseteq\mathcal U$ with $|P|=n>1$, all of whose members are missing at the start of a local delivery comparison. For a received set $\mathcal A\subseteq\mathcal U$, define the coverage of $P$ as $C_P(\mathcal A)\triangleq |P\cap\mathcal A|/n$. Let $h:[0,1]\rightarrow\mathbb R$ assign utility to this coverage. An affine $h$ values each additional member equally, while a nondecreasing convex $h$ captures situations where additional evidence can become more valuable as the support approaches completion.

Under atomic and fragmented delivery, denote the random coverage $C_P(\mathcal A)$ by $C_{\mathrm{pkg}}$ and $C_{\mathrm{frag}}$, respectively. To isolate the role of delivery coupling, compare these two coverage laws at a common mean $\eta\in(0,1)$. An atomic delivery of $P$ has the endpoint law
\begin{equation}
C_{\mathrm{pkg}}=
\begin{cases}
1,&\text{with probability }\eta,\\
0,&\text{with probability }1-\eta,
\end{cases}
\label{eq:pkg_coverage_random}
\end{equation}
whereas fragmented delivery has a coverage variable satisfying
\begin{equation}
C_{\mathrm{frag}}\in[0,1],
\qquad \mathbb E[C_{\mathrm{frag}}]=\eta.
\label{eq:fragmented_coverage_random}
\end{equation}
The fragmented law may arise from independent block erasures, GE bursts, or another correlated delivery process. The equal-mean comparison holds the expected amount of evidence fixed and measures how its distribution over incomplete and complete supports affects utility. The following result applies a classical convex-order bound \cite{Shaked2007StochasticOrders} to support coverage.

\begin{theorem}[Convex-order comparison of atomic and fragmented delivery]
\label{thm:convex_order_delivery}
Let $C_{\mathrm{pkg}}$ and $C_{\mathrm{frag}}$ satisfy \eqref{eq:pkg_coverage_random} and \eqref{eq:fragmented_coverage_random}, respectively. For every convex $h:[0,1]\rightarrow\mathbb R$,
\begin{equation}
\mathbb E[h(C_{\mathrm{pkg}})]
\ge\mathbb E[h(C_{\mathrm{frag}})].
\label{eq:convex_order_package}
\end{equation}
The inequality is reversed for every concave $h$, and equality holds for every affine $h$. In addition, the endpoint law has the largest variance at the common mean,
\begin{equation}
\mathrm{Var}(C_{\mathrm{frag}})
\le\mathrm{Var}(C_{\mathrm{pkg}})=\eta(1-\eta).
\label{eq:max_variance_endpoint}
\end{equation}
\end{theorem}

\begin{proof}
For convex $h$ and every $\xi\in[0,1]$, the chord between its endpoint values gives
\begin{equation}
h(\xi)\le(1-\xi)h(0)+\xi h(1).
\label{eq:convex_chord_bound}
\end{equation}
Applying this inequality to $C_{\mathrm{frag}}$ and taking expectation yields
\begin{align}
\mathbb E[h(C_{\mathrm{frag}})]
&\le(1-\mathbb E[C_{\mathrm{frag}}])h(0)\notag +\mathbb E[C_{\mathrm{frag}}]h(1)\notag\\
&=(1-\eta)h(0)+\eta h(1)\notag\\
&=\mathbb E[h(C_{\mathrm{pkg}})].
\end{align}
The last equality follows because $C_{\mathrm{pkg}}$ takes only the values zero and one. Concavity reverses the chord inequality, and an affine function coincides with its chord, proving the remaining utility statements. Finally, $C_{\mathrm{frag}}^2\le C_{\mathrm{frag}}$ gives
\begin{align}
\mathrm{Var}(C_{\mathrm{frag}})
&=\mathbb E[C_{\mathrm{frag}}^2]-\eta^2\notag\\
&\le\eta-\eta^2
=\mathrm{Var}(C_{\mathrm{pkg}}),
\end{align}
where the final equality uses $C_{\mathrm{pkg}}^2=C_{\mathrm{pkg}}$.
\end{proof}

At equal mean coverage, atomic delivery yields either a complete support or no support, whereas fragmented delivery can leave the support partially available. Theorem~\ref{thm:convex_order_delivery} shows that convex completion-sensitive utilities favor this concentration on complete or empty supports, while an affine coverage measure assigns both delivery laws the same expected value.

Two utility families make this distinction explicit,
\begin{equation}
h_{\mathrm{full}}(\xi)=\mathds{1}[\xi=1],
\qquad h_k(\xi)=\xi^k,\quad k\ge1.
\label{eq:registered_coherent_utilities}
\end{equation}
For complete-support utility, the expected utilities are $\eta$ under atomic delivery and $\Pr(C_{\mathrm{frag}}=1)$ under fragmented delivery. Using $\mathbb E[C_{\mathrm{frag}}]=\eta$, their difference becomes
\begin{align}
&\mathbb E[h_{\mathrm{full}}(C_{\mathrm{pkg}})]
-\mathbb E[h_{\mathrm{full}}(C_{\mathrm{frag}})]\notag\\
&\qquad=\mathbb E\!\left[C_{\mathrm{frag}}\mathds{1}[C_{\mathrm{frag}}<1]\right]\ge0.
\label{eq:full_support_gap}
\end{align}
For power utilities with $k>1$, $C_{\mathrm{pkg}}^k=C_{\mathrm{pkg}}$, whereas $C_{\mathrm{frag}}^k<C_{\mathrm{frag}}$ whenever $0<C_{\mathrm{frag}}<1$. The equal-mean condition therefore gives
\begin{align}
&\mathbb E[h_k(C_{\mathrm{pkg}})]
-\mathbb E[h_k(C_{\mathrm{frag}})]\notag\\
&\qquad=\mathbb E[C_{\mathrm{frag}}-C_{\mathrm{frag}}^k]\ge0.
\label{eq:convex_moment_gap}
\end{align}
Both gaps are strict whenever $\Pr(0<C_{\mathrm{frag}}<1)>0$, since their integrands are positive on $(0,1)$. Thus, the probability assigned to partially completed supports gives an explicit, measurable source of utility separation. Equations~\eqref{eq:full_support_gap} and \eqref{eq:convex_moment_gap} define the matched-mean endpoint benchmark used to assess this separation.

To measure coherent completion over the entire clip, evaluate every policy on the fixed catalog $\mathcal C$ from Sec.~\ref{subsec:atomic_transport}. This keeps the analysis supports common even when GL changes the transmitted packages. For each $p\in\mathcal C$, define
\begin{equation}
C_p(\mathcal A_r)\triangleq
\frac{|\mathcal P_p\cap\mathcal A_r|}{|\mathcal P_p|},
\qquad r=0,\ldots,R,
\label{eq:canonical_support_coverage}
\end{equation}
and, for nondecreasing $h$, the support deficit
\begin{equation}
\bar D_r^h\triangleq
\frac{1}{|\mathcal C|}\sum_{p\in\mathcal C}
\left[h(1)-h\!\left(C_p(\mathcal A_r)\right)\right].
\label{eq:coherent_state_deficit}
\end{equation}
The functions $h_1$, $h_2$, $h_4$, and $h_{\mathrm{full}}$ range from linear coverage to full-support completion. In particular, the linear case satisfies
\begin{equation}
\bar D_r^{h_1}
=\frac{1}{|\mathcal C|}\sum_{p\in\mathcal C}
\frac{|\mathcal P_p\setminus\mathcal A_r|}{|\mathcal P_p|}
=\sum_{p\in\mathcal C}\sum_{e\in\mathcal P_p}
\frac{1-A_e^{(r)}}{|\mathcal C|\,|\mathcal P_p|}.
\label{eq:linear_support_deficit}
\end{equation}
It is an additive deficit with equal weight per package. For equal-size packages it reduces to the global missing-block fraction; with unequal sizes it retains the normalization by each support's size. The nonlinear choices use the same partition but distinguish the degree of completion within each support. These round-wise deficits describe the evidence available to the receiver; their timing determines how long incomplete conditioning persists during recovery.

\subsection{Accumulated Value of Early Recovery}
\label{subsec:aois_marginal_value}

A useful support has greater opportunity to improve recovery when it becomes available early enough to condition subsequent reconstructions. We first express this timing effect for the additive and support deficits, using the nonnegative interval weights from \eqref{eq:aoiis_interval_weights_main}. With $\boldsymbol\lambda=(\lambda_0,\ldots,\lambda_R)$, define
\begin{align}
\bar J_{\mathrm{AoIS}}^\nu
&\triangleq\sum_{r=0}^{R}\lambda_r\bar D_r^\nu,
\label{eq:hard_state_aois_surrogate}\\
\bar J_h
&\triangleq\sum_{r=0}^{R}\lambda_r\bar D_r^h.
\label{eq:coherent_state_auc_surrogate}
\end{align}
For the unweighted objective over $[0,t_R]$, $\lambda_0=t_0$ and $\lambda_r=\Delta_r$. These durations can depend on the evidence path through the requests and reconstruction decisions, so their dependence is retained by conditioning on $\boldsymbol\lambda$.

\begin{proposition}[Conditional decomposition of accumulated deficits]
\label{prop:expected_aois_decomposition}
For a fixed policy, let $\boldsymbol\lambda$ be its interval-weight vector, whether deterministic or random. For $e\in\mathcal U$ and $r=0,\ldots,R$, define
\begin{equation}
q_{e\mid\boldsymbol\lambda}^{(r)}\triangleq
\Pr\!\left(A_e^{(r)}=1\mid\boldsymbol\lambda\right).
\end{equation}
Then
\begin{equation}
\mathbb E\!\left[\bar J_{\mathrm{AoIS}}^\nu\mid\boldsymbol\lambda\right]
=\sum_{r=0}^{R}\lambda_r\sum_{e\in\mathcal U}
\nu_e\left(1-q_{e\mid\boldsymbol\lambda}^{(r)}\right),
\label{eq:conditional_expected_aois}
\end{equation}
and
\begin{equation}
\begin{split}
\mathbb E[\bar J_h\mid\boldsymbol\lambda]
&=\sum_{r=0}^{R}\frac{\lambda_r}{|\mathcal C|}\sum_{p\in\mathcal C}\Bigl(h(1)\\
&\quad-\mathbb E[h(C_p(\mathcal A_r))\mid\boldsymbol\lambda]\Bigr).
\end{split}
\label{eq:expected_coherent_aois_decomposition}
\end{equation}
Unconditional expectations follow by averaging over $\boldsymbol\lambda$.
\end{proposition}

\begin{proof}
Conditioned on $\boldsymbol\lambda$, binary availability gives
\begin{equation}
\mathbb E[1-A_e^{(r)}\mid\boldsymbol\lambda]
=1-q_{e\mid\boldsymbol\lambda}^{(r)}.
\end{equation}
Substituting \eqref{eq:hard_missing_surrogate} into \eqref{eq:hard_state_aois_surrogate}, taking conditional expectation, and interchanging the finite sums over $e$ and $r$ yields \eqref{eq:conditional_expected_aois}. The same steps with \eqref{eq:coherent_state_deficit} and \eqref{eq:coherent_state_auc_surrogate} yield \eqref{eq:expected_coherent_aois_decomposition}. The tower property then gives the unconditional expectations. No independence among delivered elements or between evidence and elapsed time is needed.
\end{proof}

The two expressions retain different information about delivery. The additive deficit depends only on elementwise availability probabilities, whereas a nonlinear support deficit also depends on the joint coverage law through $h(C_p(\mathcal A_r))$. With fixed weights, equal elementwise availability probabilities therefore imply equal expected additive deficits while allowing different expected nonlinear support deficits. This is how the support-completion distinction enters a trajectory measure.

To quantify the value of earlier availability, fix an interval-weight vector and define the remaining exposure starting with round $s$ by
\begin{equation}
\Omega_s\triangleq\sum_{r=s}^{R}\lambda_r,
\qquad s=1,\ldots,R.
\label{eq:suffix_aois_weight}
\end{equation}
Suppose the availability probability of an element $e$ increases by $\delta\ge0$ in every round $r\ge s$, with its earlier probabilities and all other element probabilities unchanged. The reduction in the expected accumulated additive deficit is exactly
\begin{equation}
\sum_{r=s}^{R}\lambda_r\nu_e\delta
=\delta\nu_e\Omega_s.
\label{eq:marginal_early_availability}
\end{equation}
For $s<R$, $\Omega_s-\Omega_{s+1}=\lambda_s\ge0$, so the same sustained availability improvement has at least as much value when it starts earlier. Under $\kappa(\tau)=1$, $\Omega_s=t_R-t_{s-1}$ is the elapsed duration covered by rounds $s,\ldots,R$ under the checkpoint convention of Sec.~\ref{subsec:package_harq_gl}.

The timing effect extends to the general recovery cost in Sec.~\ref{subsec:package_harq_gl}. On a fixed evaluation time grid with common weights $\boldsymbol\lambda$, compare checkpoint costs $D_r$ and $\widetilde D_r$ that agree for $r<s$ and satisfy $\widetilde D_r=D_r-\delta_r$ with $\delta_r\ge0$ for $r\ge s$. Denote their weighted objectives by $J_{\mathrm{AoIS}}^\kappa$ and $\widetilde J_{\mathrm{AoIS}}^\kappa$, respectively. Then
\begin{align}
J_{\mathrm{AoIS}}^\kappa-\widetilde J_{\mathrm{AoIS}}^\kappa
&=\sum_{r=0}^{R}\lambda_r(D_r-\widetilde D_r)\notag\\
&=\sum_{r=s}^{R}\lambda_r\delta_r.
\label{eq:displayed_suffix_area_gain}
\end{align}
If $\delta_r=\delta$, the gain is $\delta\Omega_s$. Thus, a sustained reduction in recovery cost has at least as much accumulated value when it begins earlier. This identity applies to both evidence-state scores and reconstruction distortion on a common time grid.

\subsection{Local Guarantees for GL}
\label{subsec:tp_gl_unified_analysis}

The value certificate in \eqref{eq:gl_local_value_analysis} follows directly from core preservation. We now characterize the resulting local deficit reduction when all packages in each compared group are successfully delivered.


\begin{proposition}[Certified local refinement contract of GL]
\label{prop:gl_local_certification}
Fix the state $\mathcal A_{r-1}$ and a local TP group $\mathcal Q_r$. Let $\widetilde{\mathcal Q}_r\in\mathcal N_r(\mathcal Q_r)$ satisfy \eqref{eq:gl_core_guard_main} and \eqref{eq:gl_cost_guard_main}. Compare the states obtained when all packages in each respective group are successfully delivered. For $\mathcal X\in\{\mathcal Q_r,\widetilde{\mathcal Q}_r\}$, define the resulting deficit on the common local support set by
\begin{equation}
\bar D_{r|\mathcal X}^{\nu,\mathcal L}\triangleq
\sum_{e\in\mathcal L_r(\mathcal Q_r)}\nu_e
\mathds{1}\!\left[e\notin\mathcal A_{r-1}\cup\mathrm{supp}(\mathcal X)\right].
\end{equation}
Then
\begin{equation}
\bar D_{r|\widetilde{\mathcal Q}_r}^{\nu,\mathcal L}
\le\bar D_{r|\mathcal Q_r}^{\nu,\mathcal L},
\label{eq:gl_local_surrogate_dominance}
\end{equation}
and
\begin{equation}
\begin{split}
0\le{}&\bar D_{r|\mathcal Q_r}^{\nu,\mathcal L}
-\bar D_{r|\widetilde{\mathcal Q}_r}^{\nu,\mathcal L}\\
\le{}&\sum_{e\in(\mathcal L_r(\mathcal Q_r)\cap\mathcal M_{r-1})
\setminus\mathrm{core}_r(\mathcal Q_r)}\nu_e.
\end{split}
\label{eq:gl_refinement_bound}
\end{equation}
\end{proposition}

\begin{proof}
For either group, the unresolved local utility before transmission is reduced by the missing support it delivers. Hence,
\begin{equation}
\bar D_{r|\mathcal X}^{\nu,\mathcal L}
=\sum_{e\in\mathcal L_r(\mathcal Q_r)\cap\mathcal M_{r-1}}\nu_e
-F_r(\mathcal X;\mathcal Q_r).
\end{equation}
By \eqref{eq:gl_core_main} and \eqref{eq:local_universe_contains_baseline}, $F_r(\mathcal Q_r;\mathcal Q_r)$ is exactly the utility of the TP missing core. Core preservation retains every member of this core, so the deficit reduction can be written as
\begin{align}
&\bar D_{r|\mathcal Q_r}^{\nu,\mathcal L}
-\bar D_{r|\widetilde{\mathcal Q}_r}^{\nu,\mathcal L}\notag\\
&\quad=F_r(\widetilde{\mathcal Q}_r;\mathcal Q_r)-F_r(\mathcal Q_r;\mathcal Q_r)\notag\\
&\quad=\sum_{\substack{e\in\mathrm{supp}(\widetilde{\mathcal Q}_r)\cap\mathcal L_r(\mathcal Q_r)\\
e\in\mathcal M_{r-1}\setminus\mathrm{core}_r(\mathcal Q_r)}}\nu_e.
\label{eq:gl_exact_local_gain}
\end{align}
Nonnegative utilities give the lower bound and \eqref{eq:gl_local_surrogate_dominance}. The summation set is contained in $(\mathcal L_r(\mathcal Q_r)\cap\mathcal M_{r-1})\setminus\mathrm{core}_r(\mathcal Q_r)$, which gives the upper bound in \eqref{eq:gl_refinement_bound}. The cost constraint \eqref{eq:gl_cost_guard_main} ensures that this support guarantee is obtained without increasing the local request cost.
\end{proof}

Proposition~\ref{prop:gl_local_certification} shows that, when each compared group is successfully delivered, GL retains the TP missing core and any local gain comes from additional missing evidence within the local support set.

At equal mean coverage, atomic delivery changes the joint availability of related evidence in a way that favors convex completion-sensitive utilities. When completed support enables a sustained reduction in recovery cost, the same improvement contributes over a longer remaining interval if it begins earlier on a common time grid. Together, these results show how the retransmission primitive shapes joint evidence availability and how the timing of sustained recovery improvements determines their contribution to accumulated cost.

\section{Experimental Results}
\label{sec:experiments_results}

\subsection{Experimental Setup}
\label{subsec:exp_setup_baselines}

We evaluate recovery under a fixed pretrained DiffuEraser receiver~\cite{DiffuEraser2025}, using clips from DAVIS 2017 trainval 480p~\cite{PontTuset2017DAVIS} and YouTube-VOS validation~\cite{Xu2018YouTubeVOS}. All methods share the encoder, initial payload, latent partition, recovery-state scoring rule, quality evaluator, and time-cost model. Comparisons are paired by clip, channel seed, PER, HARQ horizon, and communication and reconstruction budgets. The GE channel parameters match each target PER with a nominal mean erasure burst of four transmitted objects. This common object-level channel law follows Sec.~\ref{subsec:atomic_transport}, with package size charged through communication cost and transmission duration.

Table~\ref{tab:main_exp_params} lists the evaluation settings. The package limits and score weights remain fixed across datasets and operating conditions. The time costs specify the interaction model in \eqref{eq:time_increment_main}. We compare TP and GL with the following block-native baselines and scheduling references to examine evidence acquisition and reconstruction timing within this shared system.
\begin{itemize}[leftmargin=0.4cm,itemsep=1pt,topsep=2pt]
    \item \textbf{Greedy block requests (GB)} select currently missing latent blocks for singleton transmission.
    \item \textbf{Tube-weighted block requests (TWB)} rank singleton blocks using tube information. This is the main comparison for distinguishing package delivery from tube-aware prioritization.
    \item \textbf{Hysteresis trigger (HT)} retains GB's evidence-acquisition rule and applies a high/low-threshold reconstruction trigger.
    \item \textbf{Offline planning (OP)} plans reconstruction timing offline using a simplified surrogate objective under the same resource budgets. It provides a scheduling reference along a block-native evidence path.
\end{itemize}
GB, TWB, TP, and GL share the same reconstruction trigger, so their comparison focuses on evidence acquisition. HT and OP provide additional references for reconstruction scheduling along block-native evidence paths.

\begin{table}[!t]
\centering
\caption{Evaluation settings. \\Shared parameters are fixed across both datasets.}
\label{tab:main_exp_params}
\renewcommand{\arraystretch}{1.08}
\setlength{\tabcolsep}{4pt}
\footnotesize
\begin{tabular}{@{}lcc@{}}
\toprule
\textbf{Parameter} & \textbf{DAVIS} & \textbf{YouTubeVOS} \\
\midrule
HARQ horizon $R$ & 6 & 8 \\
Reconstruction budget $b_c$ & $\{2,3\}$ & $\{3,4\}$ \\
Communication budget $K$ & $\{8,16\}$ & $\{24,32\}$ \\
\midrule
Nominal burst length & \multicolumn{2}{c}{4 transmitted objects} \\
Package size and frame count & \multicolumn{2}{c}{4-24 blocks; at most 3 frames} \\
Score weights $(w_1,w_2,w_3)$ & \multicolumn{2}{c}{$(1,0.5,0.25)$} \\
Trigger threshold $\theta_{\mathrm{trig}}$ & \multicolumn{2}{c}{0.35} \\
Reconstruction time $c_{\mathrm{inp}}$ & \multicolumn{2}{c}{$3.0\,\mathrm{s}$} \\
Block transmission time $c_{\mathrm{pkt}}$ & \multicolumn{2}{c}{\makecell[c]{$1.024\times10^{-4}\,\mathrm{s}$\\(1024-bit packet at 10 Mbps)}} \\
Feedback time $c_{\mathrm{RTT}}$ & \multicolumn{2}{c}{$0.01\,\mathrm{s}$} \\
\bottomrule
\end{tabular}
\end{table}

Evidence acquisition continues between reconstruction calls. We assess this process through the amount and spatial arrangement of missing evidence and the persistence of delivery failures, all available at the receiver without running the generative model. The recovery cost in \eqref{eq:aoiis_auc_evaluated_main} is instantiated as $D_r=\hat D_r\in[0,1]$, with
\begin{equation}
\hat D_r=\frac{1}{4}\left(
d_r^{\mathrm{miss}}+d_r^{\mathrm{comp}}
+d_r^{\mathrm{bdry}}+d_r^{\mathrm{burst}}
\right).
\label{eq:online_recovery_score}
\end{equation}
Here, $d_r^{\mathrm{miss}}$ is the missing-block fraction. The terms $d_r^{\mathrm{comp}}$ and $d_r^{\mathrm{bdry}}$ are frame-averaged connected-component counts and boundary lengths of the missing mask, normalized by $N$ and $4N$, respectively. The term $d_r^{\mathrm{burst}}$ counts consecutive rounds containing erasures, including initialization, normalized by $R+1$.
These normalizations keep all four components in $[0,1]$. The missing fraction corresponds to the additive deficit in \eqref{eq:hard_missing_surrogate} with $\nu_e=1/(TN)$. The spatial descriptors distinguish layouts with similar missing fractions, while the erasure history records recent interruptions to evidence delivery. Equal weighting provides a simple, fixed aggregation shared across all methods and conditions.

Choosing $\kappa(\tau)=1$ assigns equal importance to equal-duration intervals, so AoIS-AUC accounts for the persistence of unresolved recovery conditions over communication and computation time. The remaining-exposure analysis in Sec.~\ref{subsec:aois_marginal_value} then characterizes the value of sustained early cost reductions under common interval weights. Paired differences are method A minus method B, so negative AoIS gaps favor A. Computation counts reconstruction calls, including initialization, and endpoint reconstruction quality is measured by PSNR, SSIM and LPIPS.

We also measure recovery relative to each run's lowest score, $\hat D_\star=\min_{0\le r\le R}\hat D_r$. The rec50 crossing time is
\begin{equation}
\tau_{50}\triangleq\inf\left\{t_r:
\frac{\hat D_0-\hat D_r}{\max\{\hat D_0-\hat D_\star,\epsilon\}}\ge\frac12\right\},
\label{eq:recovery_crossing_time}
\end{equation}
where $r=0,\ldots,R$, $\epsilon>0$ is a numerical tolerance, and $\inf\emptyset=+\infty$. We report the fraction crossing within the interaction horizon and the mean capped time $\min\{\tau_{50},t_R\}$. Rec50 records the first relative recovery crossing of the score, while AoIS-AUC accounts for the complete score trajectory.

\begin{figure}[!t]
  \centering
  \includegraphics[width=\linewidth]{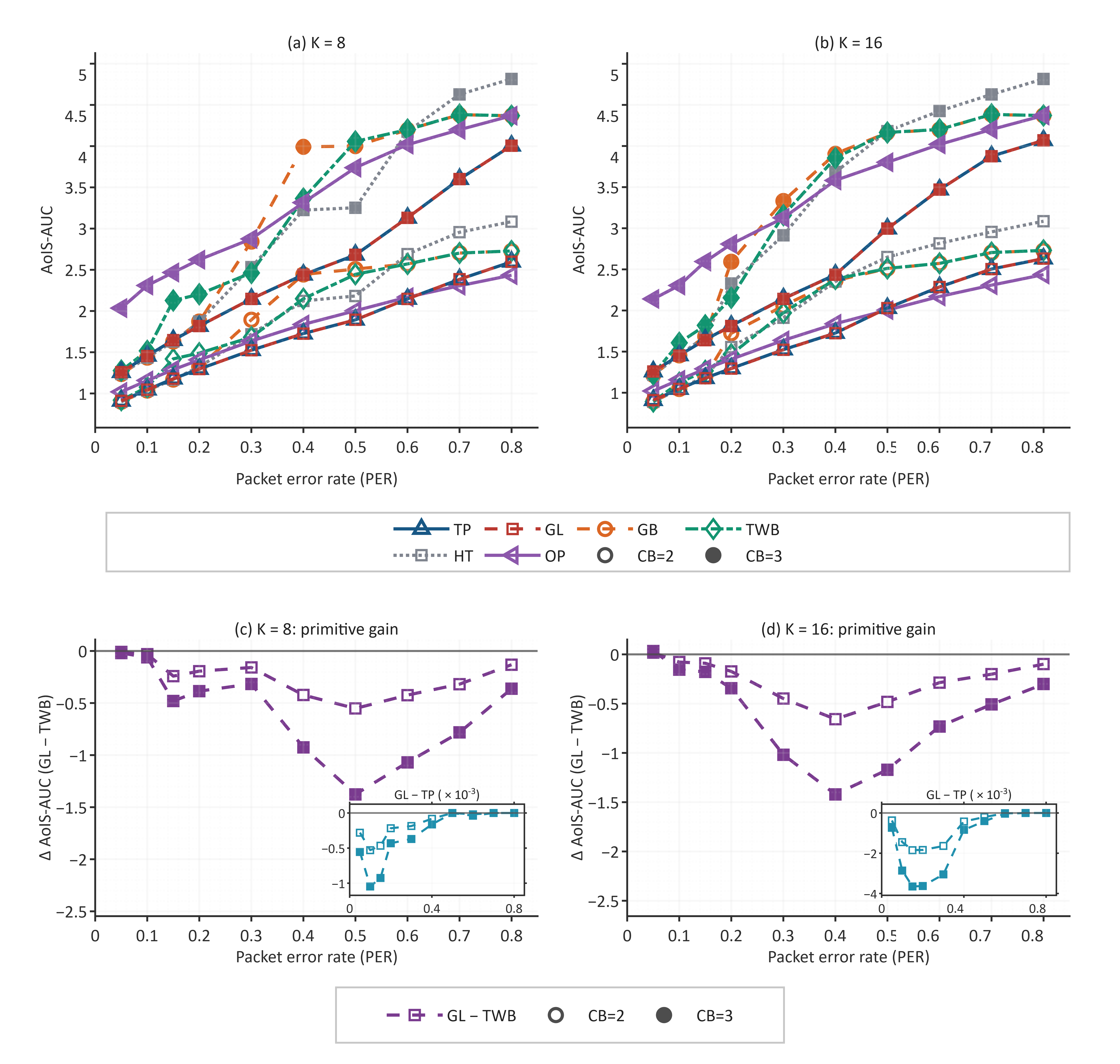}
  \caption{DAVIS AoIS-AUC and paired GL-TWB differences. Insets show GL-TP differences; open and filled markers distinguish reconstruction budgets. Curves report clip means.}
  \label{fig:davis_main_sweep}
\end{figure} 

\begin{figure}[!t]
  \centering
  \includegraphics[width=\linewidth]{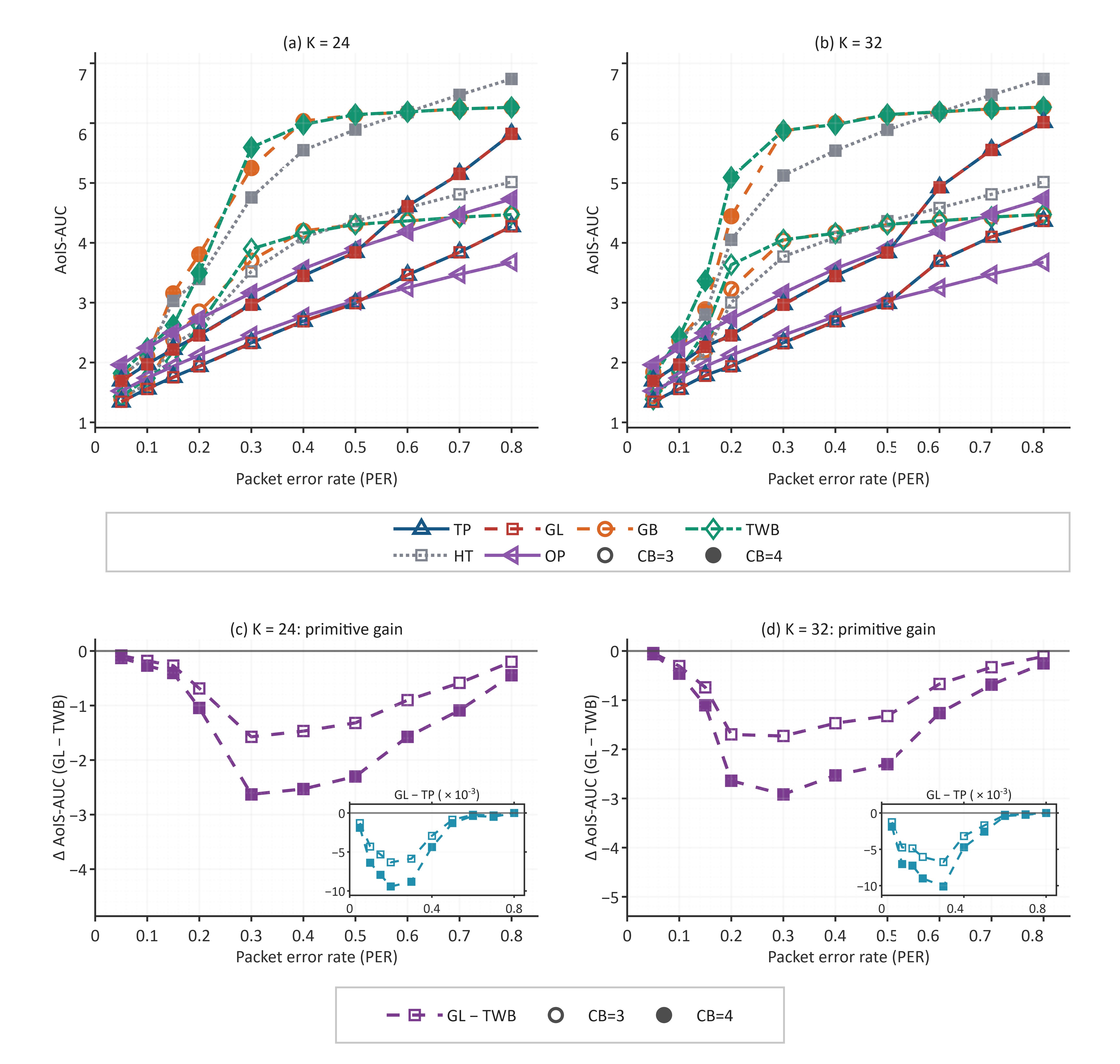}
  \caption{YouTubeVOS AoIS-AUC and paired differences, with the conventions of Fig.~\ref{fig:davis_main_sweep}.}
  \label{fig:ytvos_main_sweep}
\end{figure}

\subsection{Results and Discussion}
\label{subsec:results_discussion}

Figs.~\ref{fig:davis_main_sweep} and~\ref{fig:ytvos_main_sweep} show the recovery benefit of package-native delivery across channel and budget settings. Relative to TWB, TP reduces mean AoIS-AUC by $16.6\%$ on DAVIS and $25.6\%$ on YouTubeVOS. The paired gaps show a broad advantage at intermediate PER under both communication budgets, with larger absolute reductions at the higher reconstruction budget. The separation is small in near-clean channels and narrows again under severe erasures. Since TWB already exploits tube information and shares the reconstruction trigger, these gains identify the contribution of atomic package delivery beyond tube-aware singleton ranking.

TP and GL are nearly indistinguishable on the main plots, while the insets resolve the additional reductions from local refinement. These reductions are concentrated at low-to-moderate PER, become more pronounced on YouTubeVOS and with larger reconstruction budgets, and diminish toward zero at high PER. The differences between GL and TP remain much smaller than the gaps of TP and TWB, placing the dominant observed improvement at the change in retransmission primitive. HT improves on GB over part of the intermediate-PER range, but this benefit reverses under severe erasures, where its AoIS-AUC exceeds both GB and the package-native policies. Although OP can attain lower AoIS-AUC in some high-PER settings, it plans reconstruction timing offline and is included only as a scheduling reference.

\begin{figure}[!t]
  \centering
  \includegraphics[width=\linewidth]{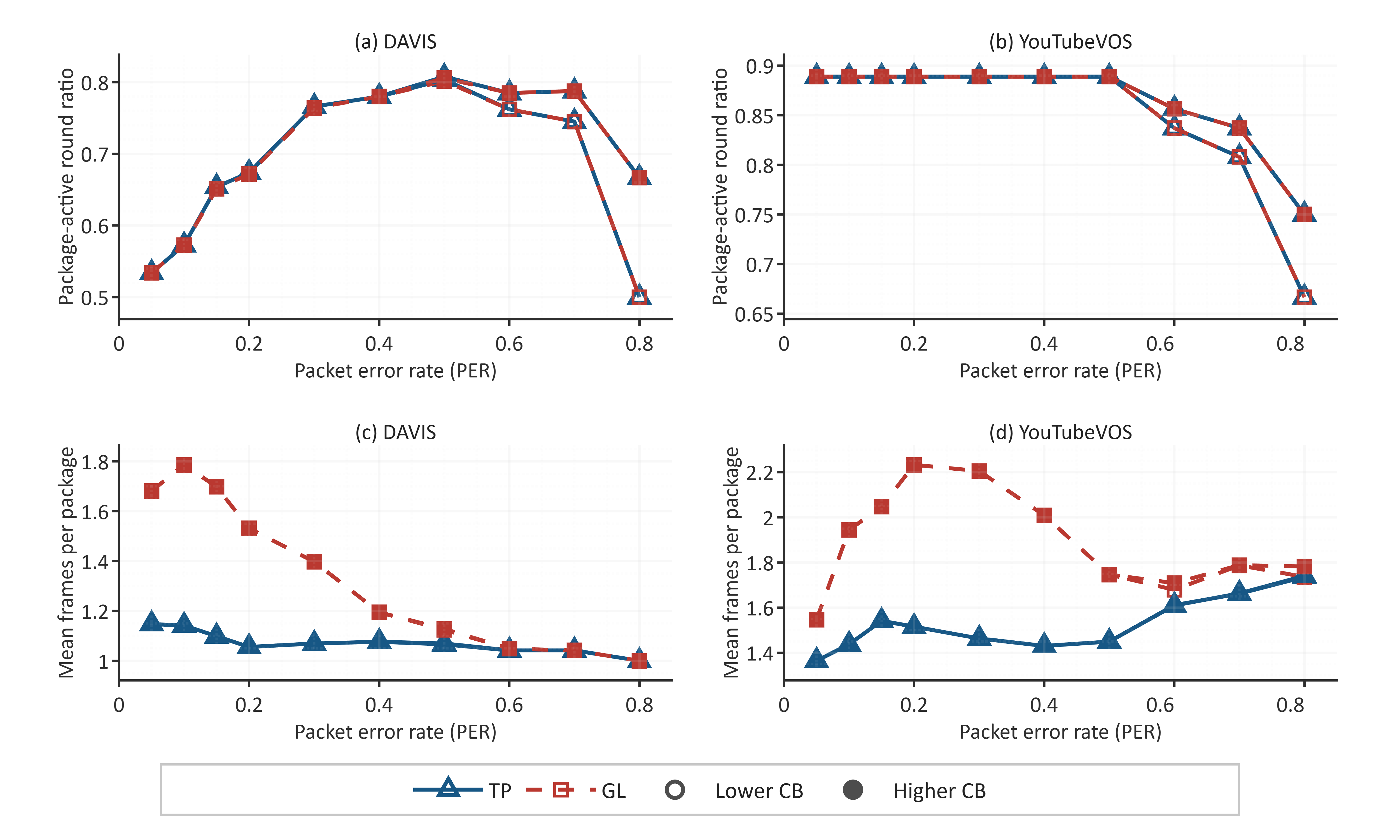}
  \caption{Fraction of request rounds containing package transmissions and mean number of represented frames per selected package.}
  \label{fig:transport_primitive}
\end{figure}

\begin{figure}[!t]
  \centering
  \includegraphics[width=\linewidth]{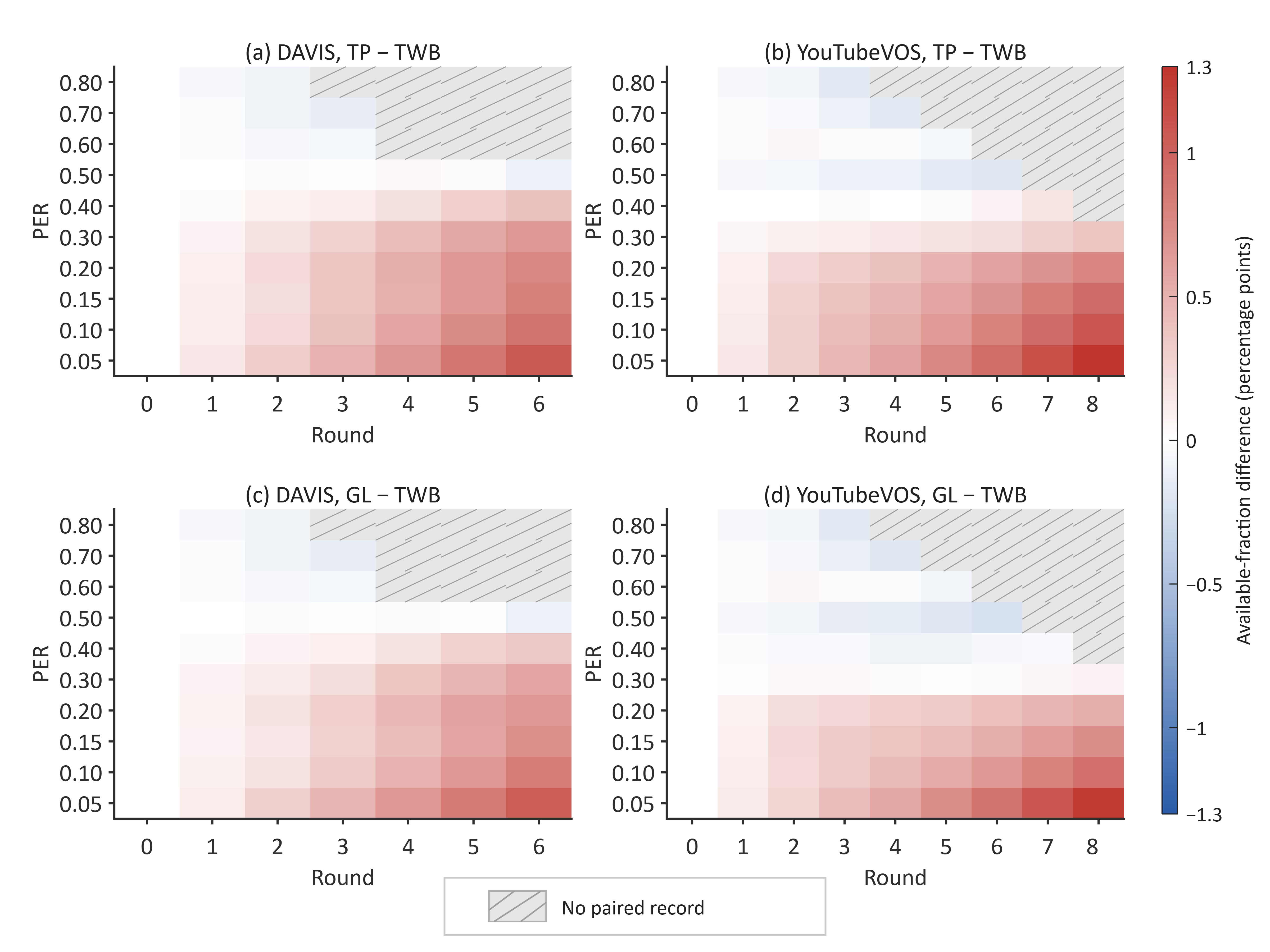}
  \caption{Paired differences in available latent-block fraction relative to TWB over HARQ rounds and PER, measured in percentage points. Hatched cells indicate unavailable paired records.}
  \label{fig:availability_path}
\end{figure}

The nearly coincident curves in the upper panels of Fig.~\ref{fig:transport_primitive} indicate that TP and GL use package transmissions at almost the same frequency, averaging approximately $69\%$ of request rounds on DAVIS and $86\%$ on YouTubeVOS. The lower panels reveal a clearer difference in package composition. The mean number of represented frames increases from TP's $1.07$ to GL's $1.35$ on DAVIS and from $1.52$ to $1.90$ on YouTubeVOS. Thus, local refinement changes the temporal composition of the selected packages while leaving the frequency of package transmission nearly unchanged. GL reshapes packages in approximately half of the recorded refinement decisions. These adjustments retain TP's missing support without increasing request cost, consistent with the local guarantee in Proposition~\ref{prop:gl_local_certification}.

The available-block fractions in Fig.~\ref{fig:availability_path} remain close to those of TWB, with recorded differences within approximately $1.3$ percentage points for both TP and GL. The clearest positive differences occur at the lowest PER and grow over successive rounds, yet the corresponding AoIS-AUC separation in Figs.~\ref{fig:davis_main_sweep} and~\ref{fig:ytvos_main_sweep} remains small. At intermediate PER, the availability advantage has diminished while the AoIS-AUC reduction becomes most pronounced. Thus, the strongest recovery gains do not coincide with the largest increases in received evidence. Small quantity differences naturally arise from request composition and erasure outcomes under matched communication budgets. Their different trend from AoIS-AUC motivates examining how the received blocks complete related supports and when those supports become available.

\begin{figure}[!t]
  \centering
  \includegraphics[width=\linewidth]{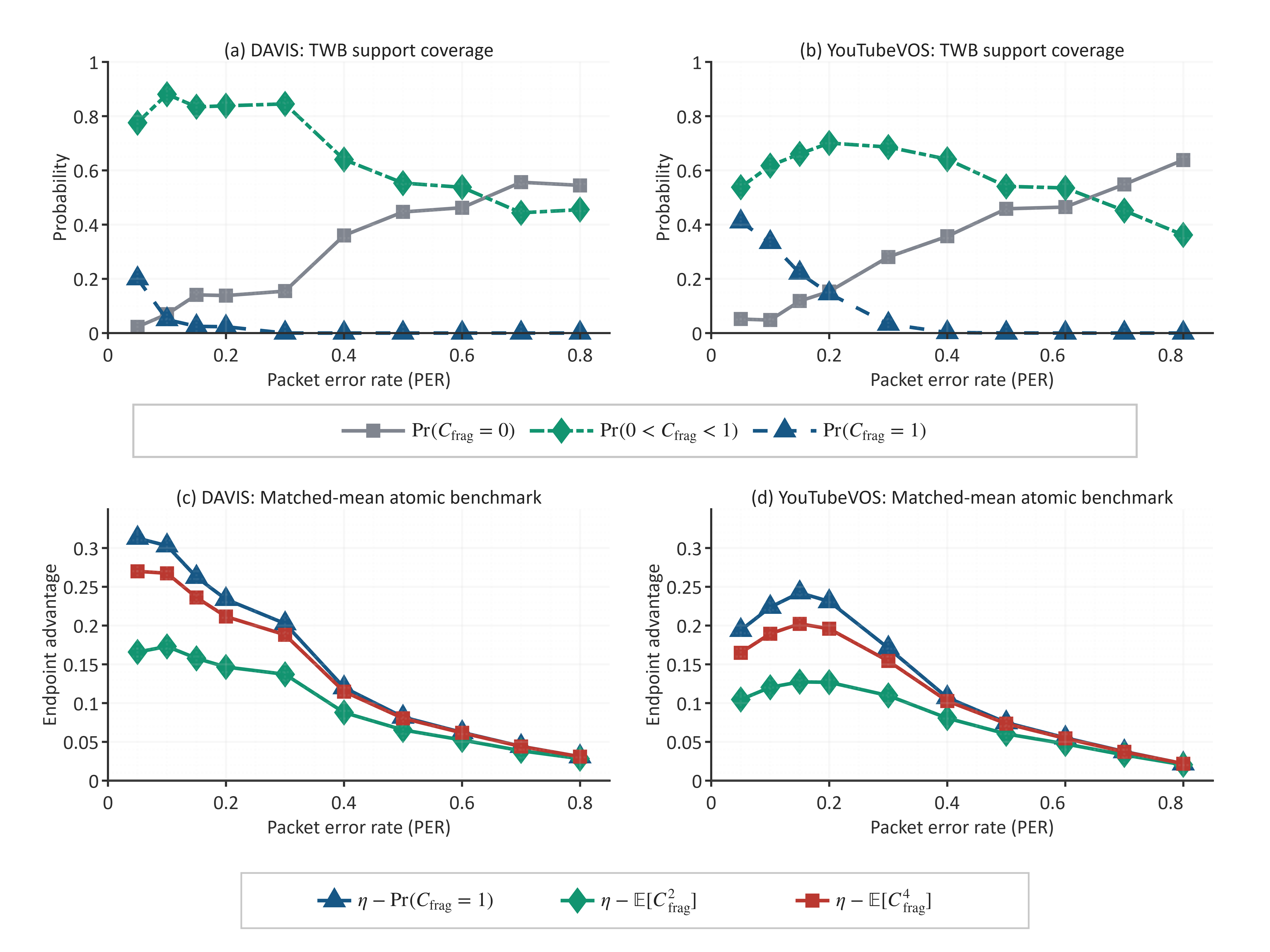}
  \caption{Observed TWB coverage law and matched-mean endpoint utility gaps, where $\eta=\mathbb E[C_{\mathrm{frag}}]$.}
  \label{fig:coherent_law}
\end{figure} 

Although TWB prioritizes blocks using tube information, related supports often remain only partly available. In the upper panels of Fig.~\ref{fig:coherent_law}, the probability of partial coverage ranges from $0.44$ to $0.88$ on DAVIS and from $0.36$ to $0.70$ on YouTubeVOS. The lower panels quantify the utility difference associated with these partial states by comparing the observed TWB coverage law with an atomic delivery law at the same mean coverage, using \eqref{eq:full_support_gap} and \eqref{eq:convex_moment_gap}. The complete-support utility gap averages $0.165$ and $0.136$, respectively, and the $h_2$ and $h_4$ gaps remain positive throughout the sweep. The affine gap is zero because mean coverage is matched, whereas the positive nonlinear gaps reflect the additional value assigned to completing related supports. TP and GL act on this distinction by committing all members of each successfully delivered package together. The comparison therefore explains why changing which blocks are delivered together can provide recovery value beyond prioritizing those blocks individually.

\begin{figure}[!t]
  \centering
  \includegraphics[width=\linewidth]{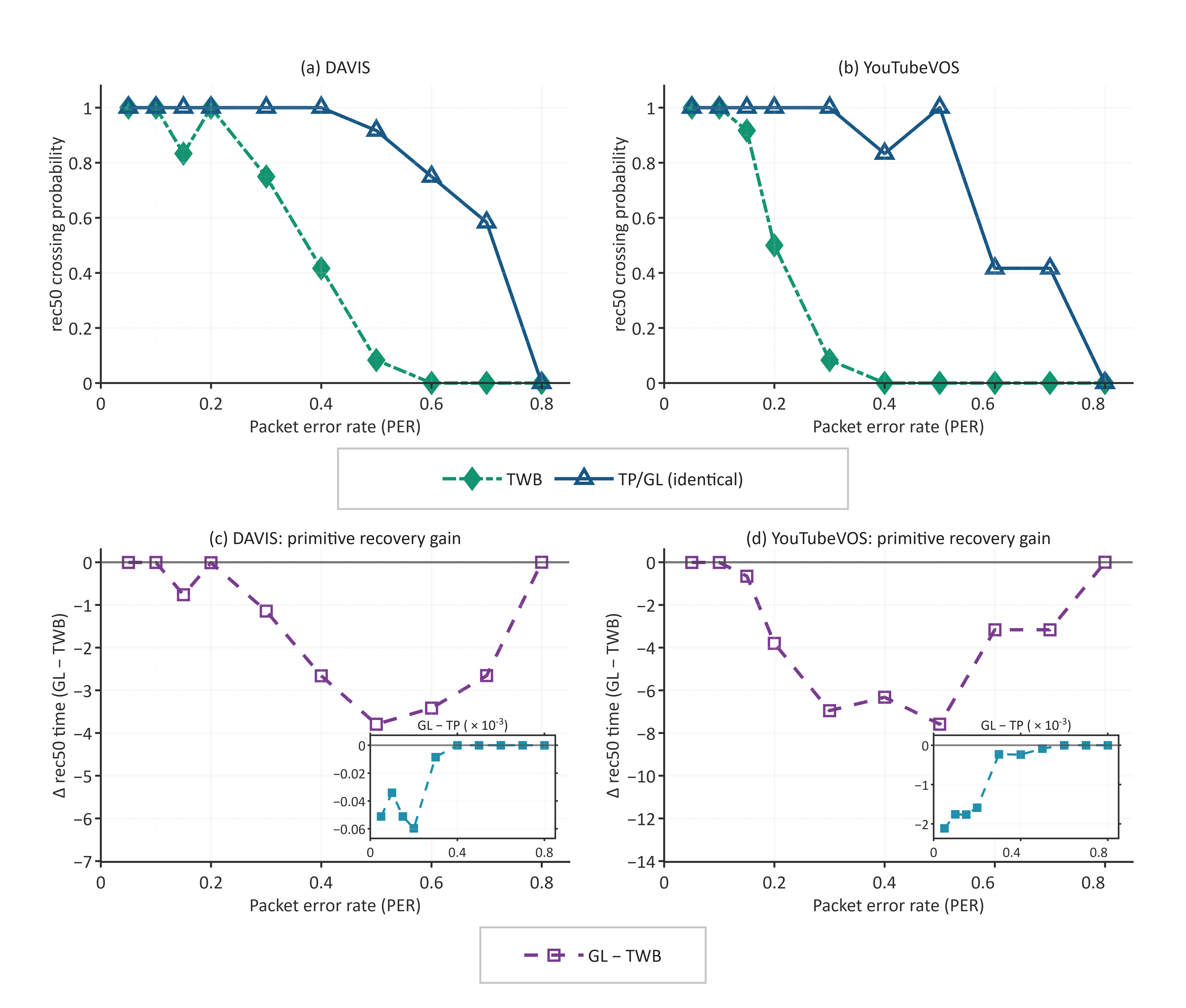}
  \caption{Recovery-state rec50 crossing probability and capped-time differences relative to TWB. TP and GL share the probability trace; insets show GL-TP time differences.}
  \label{fig:recovery}
\end{figure}

Fig.~\ref{fig:recovery} compares how often and how quickly the policies reach the rec50 target defined in \eqref{eq:recovery_crossing_time}. Averaged over the PER sweep, the proportion of runs reaching rec50 within the interaction horizon increases from $50.8\%$ for TWB to $82.5\%$ for TP and GL on DAVIS, and from $35.0\%$ to $76.7\%$ on YouTubeVOS. Relative to TWB, TP reduces the mean capped rec50 time by approximately $1.45$ and $3.16$ seconds, respectively. The time advantage is most pronounced at intermediate PER, where the AoIS-AUC gains are also substantial. TP and GL have identical rec50 attainment rates, but the negative GL-TP differences in the insets reveal an additional, smaller timing benefit from local refinement at low-to-moderate PER, particularly on YouTubeVOS. The higher rec50 attainment rates and shorter capped rec50 times accompany lower AoIS-AUC, supporting the role of recovery timing emphasized by the remaining-exposure analysis in Sec.~\ref{subsec:aois_marginal_value}.

\begin{figure}[!t]
  \centering
  \includegraphics[trim=0 0.5cm 0 0, clip, width=\linewidth]{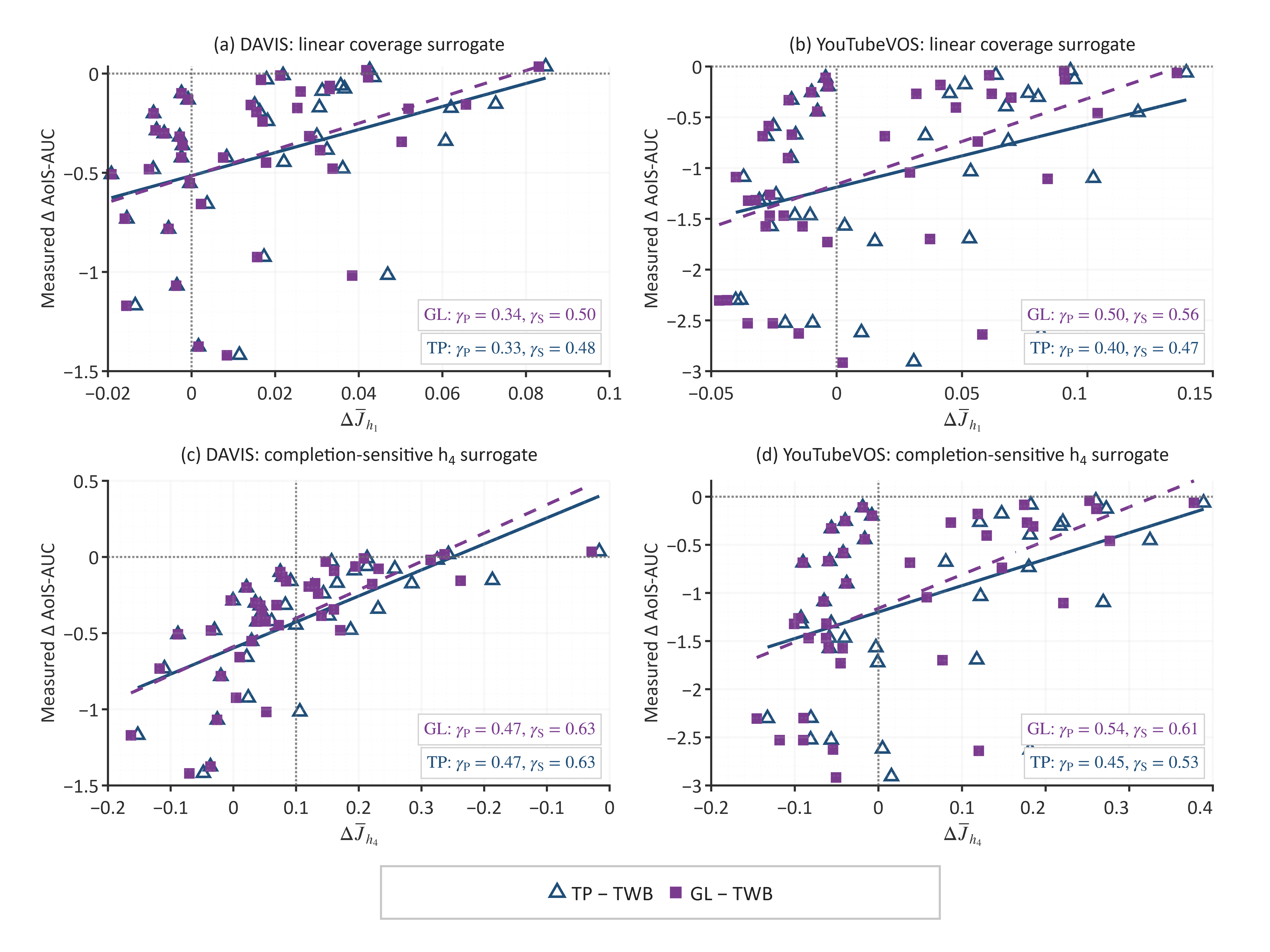}
  \caption{Paired gaps in the accumulated support deficits $\bar J_{h_1}$ and $\bar J_{h_4}$ versus measured AoIS gaps. Markers show clip means at each operating point. Pearson ($\gamma_{\mathrm P}$) and Spearman ($\gamma_{\mathrm S}$) correlations are computed from the underlying paired clip records.}
  \label{fig:surrogate_coupling}
\end{figure}

Fig.~\ref{fig:surrogate_coupling} further relates the observed recovery gains to the evolution of support coverage. We compare the TP--TWB and GL--TWB gaps in AoIS-AUC with the corresponding gaps in the accumulated deficits $\bar J_{h_1}$ and $\bar J_{h_4}$ defined in \eqref{eq:coherent_state_auc_surrogate}. For each trajectory, both deficits use the same analysis catalog and elapsed-time weights, differing only in how support coverage is valued. The linear utility $h_1$ credits each increment equally, whereas $h_4$ assigns greater marginal value as a support approaches completion. On DAVIS, replacing $h_1$ with $h_4$ raises the Pearson correlation with AoIS-AUC gaps from $0.33$--$0.34$ to $0.47$ and the Spearman correlation from $0.48$--$0.50$ to $0.63$. Both correlations also increase for both policies on YouTubeVOS. Accounting for completion therefore yields a closer association with the measured gains in both magnitude and ordering. This gives empirical relevance to the distinction in Proposition~\ref{prop:expected_aois_decomposition}, where nonlinear accumulated deficits retain joint coverage information beyond elementwise availability. Together with the matched-mean comparison in Fig.~\ref{fig:coherent_law}, these results provide evidence for support completion as a mechanism contributing to the recovery advantage of TP and GL over tube-aware singleton delivery.

\begin{figure}[!t]
  \centering
  \includegraphics[width=\linewidth]{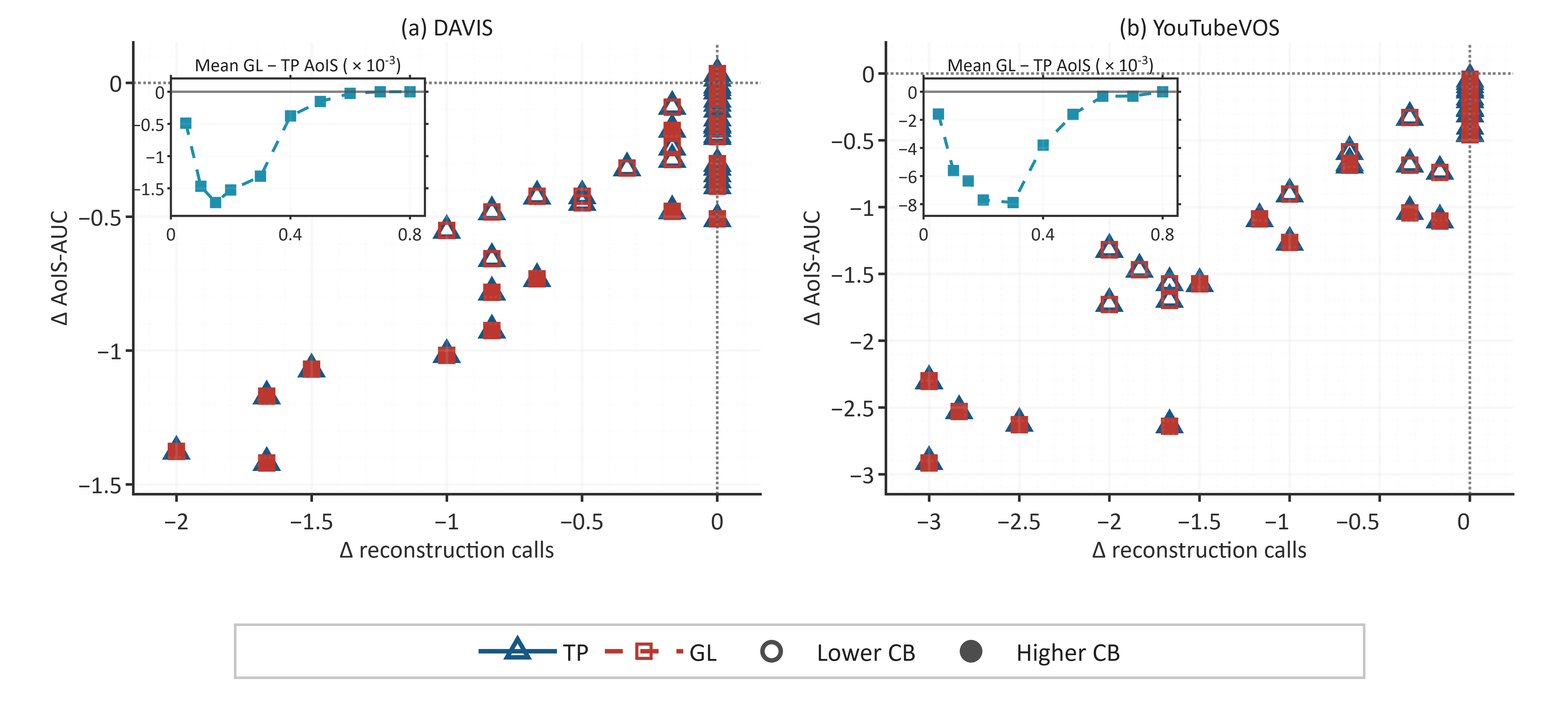}
  \caption{Paired changes in reconstruction calls and AoIS-AUC relative to TWB. Insets show the mean GL-TP AoIS difference over PER.}
  \label{fig:compute_separation}
\end{figure}

At several operating points in Fig.~\ref{fig:compute_separation}, TP and GL reduce AoIS-AUC relative to TWB without changing the number of reconstruction calls. Across the evaluated settings, both policies use fewer calls on average, with reductions of $0.39$ on DAVIS and $1.00$ on YouTubeVOS. TP and GL have the same mean number of reconstruction calls at each evaluated operating point, while the insets resolve their smaller AoIS-AUC differences. Thus, the package policies achieve their recovery gains without additional reconstruction calls, and local refinement provides a further improvement within the same reconstruction-call count.

\begin{figure}[!t]
  \centering
  \includegraphics[width=\linewidth]{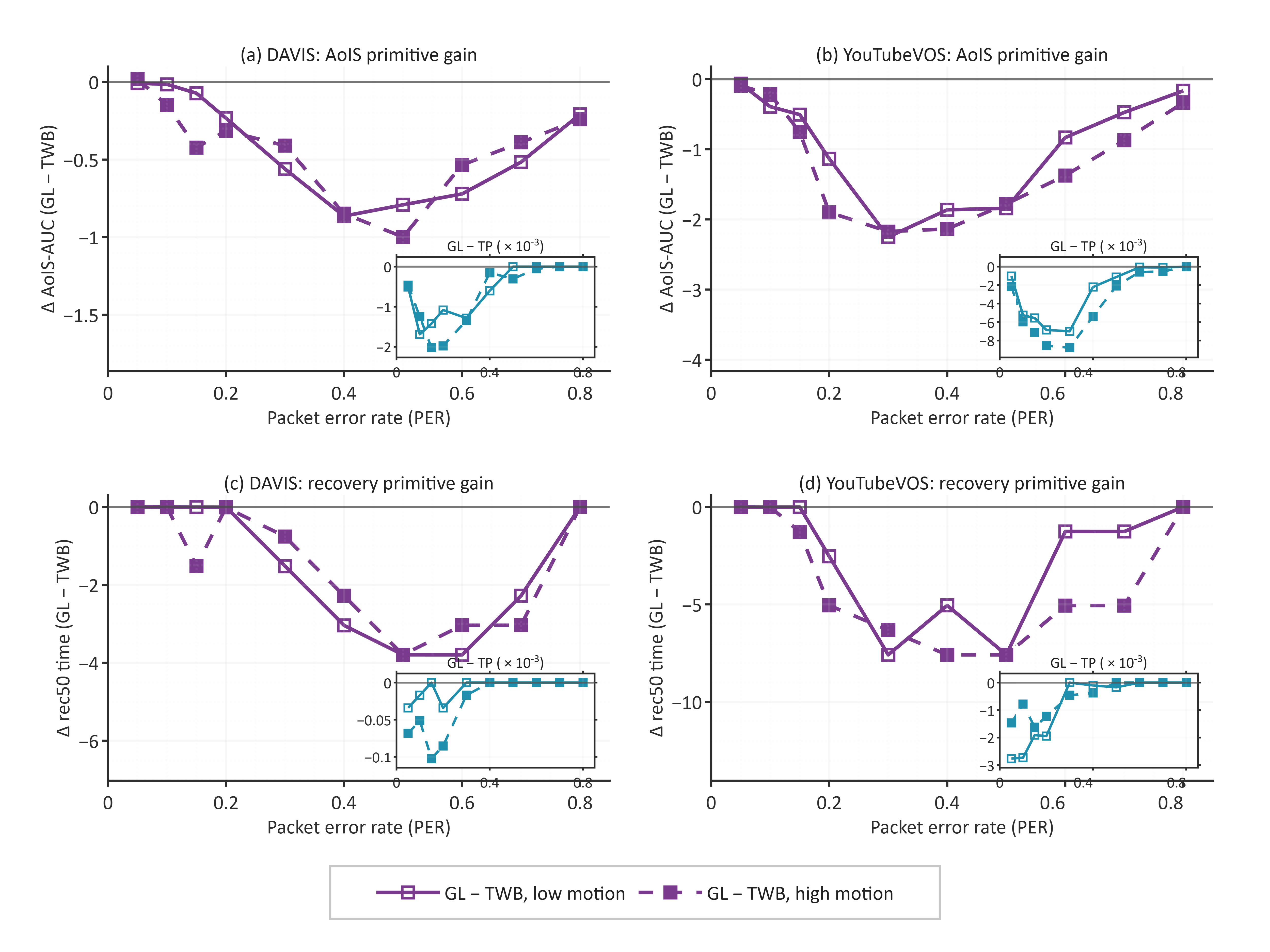}
  \caption{AoIS and capped rec50 time differences for low- and high-motion clips. Insets show GL-TP differences.}
  \label{fig:motion_robustness}
\end{figure}

Fig.~\ref{fig:motion_robustness} examines how the recovery gains vary with content dynamics. Within each dataset, clips are divided into low- and high-motion groups according to the mean absolute difference between consecutive normalized RGB frames. Both groups exhibit lower mean AoIS-AUC and shorter mean capped rec50 times than TWB, with the main improvements concentrated at intermediate PER. On DAVIS, the mean AoIS-AUC reductions are similar across the two groups. On YouTubeVOS, they reach $0.949$ for low-motion clips and $1.159$ for high-motion clips, and the high-motion group retains larger improvements in both metrics at PERs of $0.6$ and $0.7$. The insets show that GL follows these group-level trends with smaller additional gains from local refinement. At the clip level, paired comparisons after averaging over communication and reconstruction budgets give mean AoIS-AUC win rates over TWB of $86.7\%$ on DAVIS and $95.0\%$ on YouTubeVOS across the PER sweep for both policies. These results show that the recovery advantage extends across motion groups and individual clips.

\begin{figure}[!t]
  \centering
  \includegraphics[width=\linewidth]{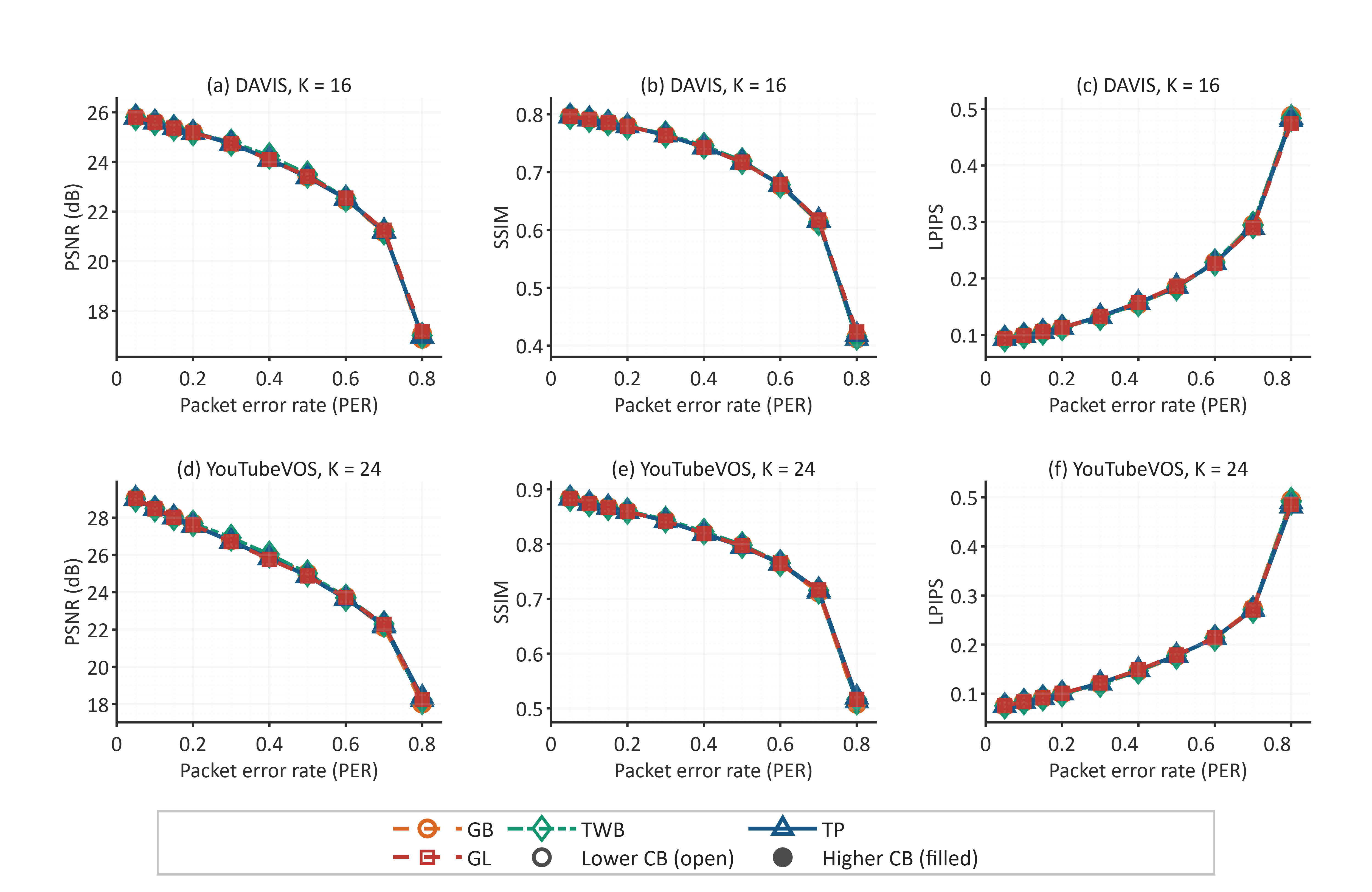}
  \caption{Endpoint PSNR, SSIM, and LPIPS at $K=16$ for DAVIS and $K=24$ for YouTubeVOS, with both reconstruction budgets over the PER sweep.}
  \label{fig:endpoint_quality}
\end{figure}

Fig.~\ref{fig:endpoint_quality} shows comparable endpoint PSNR, SSIM, and LPIPS for TP, GL, and TWB. Across the plotted settings, the dataset-level mean differences of TP and GL from TWB remain within $0.06$ dB, $8.1\times10^{-4}$, and $6.9\times10^{-4}$, respectively. The improvements in recovery timing and generative workload are therefore achieved while retaining comparable final reconstruction quality.

\subsection{Complexity Analysis}
\label{subsec:complexity_analysis}

The computational cost consists of request processing and generative reconstruction. TP and GL retain the same reconstruction network and per-call inference cost, with at most $b_c$ calls per interaction. Neither request policy requires evaluating $G$. The fixed catalog is prepared once per clip and reused throughout interaction.

For TP, let $P_r=|\mathcal V_r^{\mathrm{pkg}}|$ be the number of active packages in round $r$. A direct scan of the catalog members computes the missing fractions and identifies active packages in $O(TN)$ time, while the remaining score terms use precomputed tube metadata. Sorting the active packages and scanning the ordered list under budget $K$ give the per-round request-selection complexity $O\!\left(TN+P_r\log(1+P_r)\right)$. Since the fixed package supports partition $\mathcal U$, their member lists and the binary availability state require $O(TN)$ storage.

GL adds local candidate construction and selection to the TP step. For each group $\mathcal Q_{r,j}$, candidate supports can be represented by binary membership on $\mathcal L_r(\mathcal Q_{r,j})$. Given these representations and candidate costs, checking feasibility and evaluating $F_r$ take time linear in the local support size. Examining the candidate families and selecting the best feasible replacements therefore require $O\!\left(\sum_j |\mathcal N_r(\mathcal Q_{r,j})|\,|\mathcal L_r(\mathcal Q_{r,j})|\right)$ operations in addition to candidate construction. Extra storage is required for the registered local candidates.

\section{Conclusion}

This paper established the retransmission primitive as a protocol design variable governing the joint availability of evidence in generative video HARQ. The proposed tube-package framework commits related latent blocks atomically. TP selects fixed packages, while GL adjusts their composition without removing any missing blocks selected by TP or increasing request cost. The analysis establishes the advantage of atomic delivery for convex completion-sensitive utilities at equal mean coverage and quantifies the accumulated value of sustained early recovery improvements. In the evaluated DiffuEraser system under object-level burst erasures, TP reduces mean AoIS-AUC relative to tube-aware singleton requests by $16.6\%$ on DAVIS and $25.6\%$ on YouTubeVOS. TP and GL achieve earlier recovery-state improvement with fewer reconstruction calls and comparable endpoint quality. These findings show that organizing related evidence into atomic transport units can improve the online recovery process without modifying the generative backbone.

\bibliographystyle{IEEEtran}
\bibliography{references_final}

\end{document}